\documentclass[11pt, letterpaper]{article}

\RequirePackage[colorlinks=true,urlcolor=magenta,linkcolor=blue,citecolor=blue]{hyperref}

\title{Short Non-Interactive Proofs for Time-Space Computations}
\author{
    Ryan Williams\thanks{MIT. \texttt{rrw@mit.edu}. Work supported in part by NSF CCF-2420092 and the AI Security Institute (AISI).}\\
    \and
    Zoe Xi\thanks{MIT. \texttt{zoexi@mit.edu}. Work supported in part by the AI Security Institute (AISI).}\\
}

\date{}

\usepackage{url}
\usepackage{fullpage}

\usepackage[subtle,mathspacing=normal]{savetrees}
\usepackage{amsmath}
\usepackage{algorithm}
\usepackage[noend]{algpseudocode}
\usepackage{amssymb}
\usepackage{amsthm}
\usepackage{color}
\usepackage{array}
\usepackage{xy}
\usepackage{setspace}
\usepackage{varwidth}% http://ctan.org/pkg/varwidth
\usepackage{multicol}
\usepackage{algorithm}
\usepackage{hyperref}
\usepackage[capitalize]{cleveref}
\usepackage{todonotes}
\usepackage{enumitem}

\newtheorem{thm}{Theorem}[section]

\theoremstyle{remark}

\newtheorem{theorem}{Theorem}[section]
\newtheorem{definition}[thm]{Definition}
\newtheorem{lemma}[thm]{Lemma}
\newtheorem{proposition}[thm]{Proposition}
\newtheorem{claim}[thm]{Claim}
\newtheorem{corollary}[thm]{Corollary}

\theoremstyle{remark}
\newtheorem{remark}[thm]{Remark}

\newtheorem{fact}[thm]{Fact}

\crefname{claim}{Claim}{Claims}
\crefname{fact}{Fact}{Facts}
\crefname{conjecture}{Conjecture}{Conjectures}
\crefname{observation}{Observation}{Observations}
\crefname{problem}{Problem}{Problems}
\crefname{hypothesis}{Hypothesis}{Hypotheses}
\crefname{blackbox}{Black box}{Black boxes}
\crefname{thm}{Theorem}{Theorems}
\crefname{lem}{Lemma}{Lemmas}
\crefname{prop}{Proposition}{Propositions}
\crefname{clm}{Claim}{Claims}
\crefname{cor}{Corollary}{Corollaries}
\crefname{conj}{Conjecture}{Conjectures}
\crefname{rem}{Remark}{Remarks}
\crefname{ex}{Example}{Examples}
\crefname{prob}{Problem}{Problems}
\crefname{hyp}{Hypothesis}{Hypotheses}

\AddToHook{env/lemma/begin}{\crefalias{thm}{lemma}}
\AddToHook{env/proposition/begin}{\crefalias{thm}{proposition}}
\AddToHook{env/definition/begin}{\crefalias{thm}{definition}}
\AddToHook{env/claim/begin}{\crefalias{thm}{claim}}
\AddToHook{env/corollary/begin}{\crefalias{thm}{corollary}}
\AddToHook{env/remark/begin}{\crefalias{thm}{remark}}
\AddToHook{env/fact/begin}{\crefalias{thm}{fact}}

\renewcommand{\paragraph}[1]{\vspace{.2 cm} \noindent \textbf{#1}}

\newcommand{\eps}{\varepsilon}

\usepackage{accents}

\newcommand{\lang}{\mathcal{L}}

\newcommand{\DTISP}{\mathsf{DTISP}}
\newcommand{\poly}{\mathsf{poly}}
\newcommand{\polylog}{\mathsf{polylog}}
\newcommand{\MATIME}{\mathsf{MATIME}}
\newcommand{\sharpcsat}{\#\mathrm{CircuitSAT}}

\newcommand{\TQBF}{\mathrm{TQBF}}
\newcommand{\onetape}{\mathsf{TIME}_1}

\newcommand{\NTIME}{\mathsf{NTIME}}
\newcommand{\NP}{\mathsf{NP}}

\newcommand{\Z}{\mathbb{Z}}
\newcommand{\Q}{\mathbb{Q}}

\newcommand{\softO}{\widetilde{O}}

\DeclareMathOperator{\dist}{dist}
\newcommand{\NAND}{\mathrm{NAND}}

\newcommand{\src}{\operatorname{sources}}
\newcommand{\key}{\operatorname{key}}

\usepackage[
    backend=biber,
    style=alphabetic,
    maxnames=10,
    maxalphanames=10, 
]{biblatex}
\begin{document}

\maketitle

\begin{abstract}
  We construct \emph{non-interactive proof systems} for time $T$ and space $T^{o(1)}$ computations that are doubly-efficient, in the sense that Merlin runs in time close to $T$ and Arthur runs in time polynomially less than $T$. As one special case of our main result, we show that for every superpolynomial time-constructible $T$, every problem computable in time $T$ and space $T^{o(1)}$ has a Merlin-Arthur protocol that runs in time only $T^{3/4+o(1)}$. That is, Merlin's message is only $T^{3/4+o(1)}$ bits long, and Arthur's verification time is only $T^{3/4+o(1)}$, with perfect completeness and arbitrarily small soundness error. Furthermore, Merlin's running time is $T^{49/48+o(1)}$, and
  improves to $T^{1+o(1)}$ if $n\times n$ binary matrices can be
  multiplied over the integers in $n^{2+o(1)}$ time. 

  On the algorithmic side, our non-interactive protocol has significant implications for fine-grained complexity: \emph{every} problem that can be solved in $2^n$ time and $2^{o(n)}$ space now has a non-interactive protocol using only $2^{(3/4+o(1))n}$ time. This already improves (and generalizes) a specialized MA protocol for quantified Boolean formulas running in $2^{(4/5+o(1))n}$ time~\cite{ACJRW23}, and opens up a host of further applications. 
  
  On the complexity side, we apply our protocol to prove new lower bounds. We prove that there are problems in Merlin-Arthur linear time which cannot be solved in $n^{2+\alpha}$ time and $n^{\alpha}$ space for some $\alpha > 0$, breaking a ``quadratic time barrier'' that has existed for SAT. We also show that a natural generalization of one-tape time-$T$ Turing machines can be simulated in $T^{12/13}$ time with an MA protocol. Assuming superfast derandomization (in particular, showing ${\sf PromiseBPTIME}[n] \subseteq {\sf PromiseNTIME}[n^{1+\eps}]$ for small enough $\eps > 0$), we obtain faster nondeterministic simulations as well. 
  
\end{abstract}

\bigskip

\paragraph{AI Disclosure.} The $3/4$ exponent and prior results leading up to it were found and refined using both GPT and Claude. Both GPT and Claude were used to help understand ideas, find relevant work, and proofread. All text has been written by humans after significant editing of AI output.

\newpage
\tableofcontents
\newpage

\section{Introduction}\label{sec:intro}
\def \MA {\mathsf{MA}}
\def \IP {\mathsf{IP}}
\def \PSPACE {\mathsf{PSPACE}}
\def \TIME {\mathsf{TIME}}

In a Merlin-Arthur proof system (a.k.a.\ a non-interactive proof system), a prover (Merlin) sends a single message to a probabilistic verifier algorithm (Arthur), who tosses coins and accepts or rejects. Arthur accepts valid proofs with probability $1$, and rejects invalid proofs with high probability. The total running time of such a proof system is the length of Merlin's proof plus the running time of Arthur. Such proof systems provide a natural
generalization of $\NP$, allowing verification to be performed with randomness and small error. The complexity class of problems with polynomial-time Merlin-Arthur proof systems is denoted $\MA$~\cite{Bab85,BM88}.

What is the power of $\MA$? The power of \emph{interactive} proof systems is well known: the famous $\IP = \PSPACE$ theorem~\cite{LFKN92,Sha92} shows that probabilistic proof systems with polynomially many rounds of interaction between the prover and verifier seem significantly more powerful than $\NP$. Non-interactive
proof systems appear to be much weaker. It is widely believed that universal derandomization is possible (that is, $\mathsf{prBPP} = \mathsf{prP}$) as this follows from plausible hardness hypotheses~\cite{IW97,Vad12,DMOZ20,CT21,CT21b}. Universal derandomization implies $\MA = \NP$, so it is widely believed that non-interactive proof systems are significantly weaker than interactive ones. 

In this paper we consider a more fine-grained question on the power of
non-interactive proofs. Suppose a powerful computer claims that a program, if run for $t$ steps on your input $x$, would accept. Of course, you could check the claim by running the program yourself for about $t$ steps, but let's suppose you don't have the time. If the computer can send only one message to you, and you may toss coins, can you check that claim significantly faster? That is, which time-$t$ computations have MA proof systems in which Merlin's message
length and Arthur's running time are both at most $t^{1-\varepsilon}$, for some $\varepsilon > 0$? In other words, \emph{when can we construct fine-grained non-interactive proofs}?

\paragraph{Fine-Grained Interactive Proofs.} In the fine-grained setting, interactive proofs are reasonably well understood, through the study of \emph{doubly-efficient} interactive proofs, in which the honest prover runs in time polynomial in the time of the underlying computation and the verifier runs much faster than that computation (see the survey~\cite{Gol18}). The protocol behind $\IP = \PSPACE$ already has a fast verifier: a time-$T$, space-$S$ computation can be verified in $\poly(S, n)$ time. However, its honest prover runs in time exponential in $S$, which may be far larger than $T$, and it is a major open problem to obtain a doubly-efficient version of $\IP = \PSPACE$~\cite{BGHK25,CHKX26,Rothblum26}. Goldwasser, Kalai, and Rothblum~\cite{GKR15} introduced doubly-efficient proofs
and gave them for log-space uniform $\mathsf{NC}$ circuits, using
$\poly(\log n)$ rounds. Reingold, Rothblum, and Rothblum~\cite{RRR21} showed that every language computable in $\poly(n)$ time and $n^{\delta}$ space (for $\delta > 0$) has a doubly-efficient interactive proof with a \emph{constant} number of
rounds. Constant-round (and polylog-round) doubly-efficient proofs are now known for a variety of other settings~\cite{RRR18,GR18a,GR18b,RR20,GR20}.

None of these protocols yield fine-grained \emph{non-interactive} proofs. When we collapse constant-round protocols into two-round protocols~\cite{BM88} the running time of Arthur blows up by a polynomial, which destroys any fine-grained savings, and the result is still an Arthur-Merlin protocol rather than a non-interactive Merlin-Arthur one.

\paragraph{Fine-Grained Non-Interactive Proofs.} In the non-interactive setting, less is known. Williams~\cite{Wil16} gave an MA protocol for \emph{batch evaluation}, where Merlin can prove the values of a degree-$d$ arithmetic circuit on $K$ inputs at once, and
Arthur can verify in time roughly linear in $K\cdot d$ plus the size of the circuit. This yielded MA protocols faster than exhaustive search for a host of problems, such as $\#$SAT (in fact, counting satisfying assignments to size-$2^{o(n)}$ formulas) in $2^{(1/2+o(1))n}$ time, computing the permanent in $2^{(1/2+o(1))n}$ time, and counting orthogonal vectors in nearly-linear time. Subsequent work~\cite{BK16,Ned17,ACJRW23} has constructed MA protocols for other central problems. For example, \cite{ACJRW23} gave near-linear time MA protocols for 3-SUM, $\tilde{O}(n^2)$-time protocols for All-Pairs Shortest Paths, and $2^{4n/5}\cdot \mathrm{poly}(n)$-time protocols for verifying quantified Boolean formulas. The latter is of particular interest because it is a $\PSPACE$-complete problem. 

All fine-grained non-interactive protocols built thus far have obvious limitations. They exploit algebraic structure in a crucial way: the computation has to be expressible with very low-degree polynomials. Generic computations do not necessarily have this form: a depth-$d$ circuit can compute a polynomial of degree $2^d$; similarly, a Turing machine transition function composed for $t$ steps may have degree exponential in $t$. As a result, before our work, no MA protocol running in less than $2^n$ time was known for counting satisfying assignments of circuits of \emph{unbounded} depth. To the best of our knowledge, no MA protocol with $t^{1-\varepsilon}$ verification time was known for \emph{any} broad class of generic time-$t$ computations. There did not seem to be a reason to believe such protocols exist, either. Indeed, non-uniform versions of the hypothesis $\TIME[T] \not\subseteq \MATIME[T^{1-\eps}]$
appear as \emph{hardness assumptions} in some work on fast derandomization~\cite{DMOZ20,CT23}.\footnote{In particular, hardness against ``randomized single-valued nondeterministic circuits'' is assumed for functions in $\mathsf{E}$. These are not quite the same as Merlin-Arthur protocols, because they require Arthur to have a BPP-type promise regardless of Merlin's message.}

\subsection{Our Results}

A special case of our main result (\Cref{thm:fast-ma-precise}) is a fast MA protocol for any language in $\mathsf{DTISP}[t(n), s(n)]$ where $t$ is superpolynomial and $s = t^{o(1)}$.

\begin{theorem}[Simplified, see \Cref{thm:fast-ma-precise}]\label{thm:fast-ma}
Let $\lang \in \mathsf{DTISP}[t(n), s(n)]$ for a time-constructible superpolynomial $t(n)$ and $s(n) = t^{o(1)}$. Then $\lang$ has an MA protocol where Merlin's message length and Arthur's running time are both $t^{3/4+o(1)}$, and Merlin's running time is
$t^{49/48+o(1)}$. Moreover, Arthur only tosses $(2+o(1))\log t$ coins.
\end{theorem}

If two $h\times h$ binary matrices can be multiplied over the integers
in $h^{2+o(1)}$ time, then Merlin's running time is the near-optimal
$t^{1+o(1)}$ (see \Cref{rem:merlin-conditional}). (Recent lower
bounds~\cite{OAI26lb,VW26} rule this possibility out
for \emph{arithmetic circuits}, but not for general algorithms in a standard random-access model.) Therefore
\Cref{thm:fast-ma} may be viewed as a doubly-efficient
\emph{non-interactive} proof system for small-space computations: for
every time-$t$, space-$t^{o(1)}$ computation, Merlin runs in
nearly-$t$ time and Arthur runs in $t^{3/4+o(1)}$ time. Of course, the
verifier here is significantly slower than the interactive proof
systems given above, but our protocol is completely non-interactive.

As corollaries, we obtain fast MA protocols for counting the number of
satisfying assignments of a Boolean circuit and certifying the value
of a quantified Boolean formula.

\begin{corollary}\label{cor:sharp-sat}
  Let $C$ be a circuit with $n$ inputs and $2^{o(n)}$ gates. There
  is an MA protocol for determining the number of
  satisfying assignments of $C$ where Merlin's message length and
  Arthur's running time are both $2^{(3/4+o(1))n}$, and Merlin's running time is $2^{(49/48+o(1))n}$.  
\end{corollary}  

To our knowledge, no MA protocol with Merlin's message length and Arthur's running time below $2^n$ was previously known for counting satisfying assignments of circuits of \emph{unbounded} depth. For bounded fan-in circuits of depth $o(n)$, Williams gave a protocol with message length and running time
$2^{(1/2+o(1))n}$~\cite{Wil16}. Corollary~\ref{cor:sharp-sat} removes the depth restriction entirely.

%To our knowledge, no MA protocol with Merlin's message length andArthur's running time below $2^n$ was previously known for countingsatisfying assignments of circuits of unbounded depth. For bounded fan-in circuits of depth $o(n)$, Williams gives a protocol with message length and running time $2^{n/2+o(n)}$ \cite{Wil16}.

We also improve upon the previously best-known verification time for quantified Boolean formulas (QBF), a $\PSPACE$-complete problem:
%A quantified Boolean formula in prenex normal form (QBF) is a formula
%$(Q_1 x_1)\cdots (Q_n x_n) C(x_1, \ldots x_n)$, where each
%$Q_i\in\{\exists, \forall\}$ is a quantifier and $C$ is a Boolean
%circuit taking in $n$ inputs.\footnote{Typically a QBF is defined with $C$ as a propositional formula---our definition is more general.} 

\begin{corollary}\label{cor:qbf}
  There is an MA protocol for deciding whether a
  QBF on a circuit $C$ of size $2^{o(n)}$ is True, where
  Merlin's message length and Arthur's running time are both
  $2^{(3/4+o(1))n}$, and Merlin's running time is
  $2^{(49/48+o(1))n}$.  
\end{corollary}  

Previously the best-known bounds for Merlin's message length and
Arthur's running time were $2^{(4/5+\eps)n}$, for QBFs on formulas
(instead of circuits), due to Akmal, Chen, Jin, Raj, and Williams
\cite{ACJRW23}. Williams also gave a three-round AMA protocol for
formulas running in $2^{(2/3+o(1))n}$ time \cite{Wil16}. In contrast to these protocols, which heavily exploited the structure of
formulas, Corollary~\ref{cor:qbf} follows from Theorem~\ref{thm:fast-ma} in a completely black-box way, as every QBF on a $2^{o(n)}$-size circuit can be evaluated in $2^{(1+o(1))n}$ time and $2^{o(n)}$ space. Indeed, we can take \emph{any} deterministic computation running in $c^n$ time and polynomial space for some $c > 1$, and obtain a $c^{3n/4 + o(n)}$ time non-interactive proof for it.

\paragraph{Superquadratic Time-Space Lower Bounds for Merlin-Arthur Protocols.}  As a consequence of our protocol, we obtain an unconditional time-space lower bound on solving problems with linear-time Merlin-Arthur protocols:

\begin{theorem}\label{thm:linear-lb}
There exists $\delta > 0$ such that there are problems solvable with Merlin-Arthur protocols in $O(n)$ time that cannot be solved by any algorithm running in $n^{2+\delta}$ time and $n^{\delta}$ space.
\end{theorem}

Previously, the best-known time lower bound for linear-time Merlin-Arthur was $n^c$ time and $n^{o(1)}$ space for $c<2\cos(\pi/7)\approx 1.801$, which follows from the SAT time-space lower bounds of Williams~\cite{Wil08}, since $\mathsf{NTIME}[n] \subseteq \MATIME[n]$. Superquadratic time-space lower bounds were previously only known for models that are presumably much more powerful than Merlin-Arthur. For example, for linear-time \emph{quantum} Merlin-Arthur protocols, Mudigonda and Williams~\cite{MW21} proved a lower bound of about $n^{2.36}$ time and $n^{o(1)}$ space. \Cref{thm:linear-lb} gives the first superquadratic time bound for classical Merlin-Arthur protocols. 

For lower bounds on $\NP$ problems such as SAT, there has been a natural decades-long barrier against proving superquadratic time lower bounds in the small space setting~\cite{FLvMV05,Wil06,Wil08,BW15}. \Cref{thm:linear-lb} implies that ``superfast derandomization'', namely the hypothesis that ${\sf PromiseBPTIME}[n] \subseteq {\sf PromiseNTIME}[n^{1+\eps}]$ for small enough $\eps > 0$, would break through this barrier and show that SAT needs superquadratic time in the small-space setting. Until recently, such a hypothesis looked dubious, as it implied that the hardness hypothesis $\#$NSETH is false~\cite{CT21,CT23}. But this hypothesis is now known to be false (in fact ETH is false~\cite{OAI26eth,Ant26eth}), and it may be that weaker versions are also false. At any rate, if superfast derandomization is possible, then not only do we obtain faster nondeterministic algorithms for a variety of problems, but we also get improved \emph{time-space lower bounds}, by the above.

We also obtain a fast MA protocol for $\onetape[t(n)]$, the class of
languages decidable in time $t$ on Turing machines with
random read-only access to input and sequential access to a tape~\cite{vMR04,Wil13b}.

\begin{theorem}\label{thm:one-tape}
  Let $\lang\in\onetape[t(n)]$ for a time-constructible $t(n)\ge n$. For every $\eps > 0$, $\lang$ has a Merlin-Arthur protocol where Merlin's message length and Arthur's running time are both $\max\{t^{12/13}, n\}\,t^{\eps}$.
\end{theorem}

\subsection{Intuition}

We give here some intuition behind the proof of \cref{thm:fast-ma}. We
will sketch a simpler sublinear-time Merlin-Arthur protocol that
shares many of the main ideas behind the protocol of
\cref{thm:fast-ma}, then discuss how to extend the construction.

Let $\lang$ be a language in $\DTISP[t(n), s(n)]$, and let
$\mathcal{M}$ be a time-$t$, space-$s$ Turing machine deciding
$\lang$. There is an $\softO(s)$-size circuit $\mathcal{C}$, which we
call the \emph{transition circuit}, that takes as input a
configuration of $\mathcal{M}$ and the input bit being read and
outputs the next configuration. On an input $x$, Arthur would like to
verify that, starting from the start configuration of $\mathcal{M}$ on
$x$, after simulating $\mathcal{M}$ for $t$ steps, we reach the
accepting configuration, where we simulate a step of $\mathcal{M}$ by
applying the transition circuit.

\paragraph{A starting point: a $\Sigma_2$-protocol.} As a starting
point, let us consider a well-known ``$\Sigma_2$-protocol''
\cite{nepom1970rudimentary, fortnow2005time} for $\mathcal{L}$ where,
letting $c_i$ denote the configuration of $\mathcal{M}$ on $x$ at the
$i$th timestep, Merlin sends the configurations
$c_0, c_{\sqrt{t}}, c_{2\sqrt{t}} \ldots, c_t$ at every $\sqrt{t}$
timesteps, and Arthur co-nondeterministically guesses an
$i\in [\sqrt{t}]$ and checks that we reach $c_{i\sqrt{t}}$ after
simulating $\mathcal{M}$ for $\sqrt{t}$ steps from
$c_{(i-1)\sqrt{t}}$. For this to be an MA protocol, we need Arthur to
be a randomized algorithm instead of a co-nondeterministic algorithm,
so the goal is to figure out what else Merlin could include in his
message to allow for this.

Following the same high-level idea, we have Merlin divide the
computation into $t^\alpha$ \emph{chunks} of $t^{1-\alpha}$ steps each
and send Arthur the configurations $c_0, \ldots, c_{t^\alpha}$ at the
boundaries of each chunk, where $c_0$ and $c_{t^\alpha}$ are supposed
to be the start configuration on $x$ and the accepting configuration,
respectively (Arthur checks that this is the case), and we set
$\alpha$ later. Then we would like Arthur to check that the remaining
configurations are correct, i.e., for every $i$ we do in fact reach
configuration $c_i$ after simulating $\mathcal{M}$ from configuration
$c_{i-1}$ for $t^{1-\alpha}$ steps. The situation now is similar to
that of PCPs, where, for example, we want to verify that a 3CNF
formula is satisfiable only by checking a few local constraints; here
we want to verify that the computation is correct only by checking a
few chunks. But our chunks are much more complicated and expensive to
check than these constraints, and a priori it is not clear that such
an approach should even be possible.

\paragraph{A reduction to an algebraic problem.} The key idea is to
reduce this problem of checking chunks to an algebraic problem of
checking whether a sum of quadratic multivariate polynomials
corresponding to the chunks vanishes on some integral point, which in
some sense encodes the computation history. For each chunk $i$, we
introduce a \emph{chunk vector} $v_i$ of integers that in some sense
encodes the computation history of the chunk (e.g., it contains the
values of the gates in the transition circuit for every step in the
chunk). We also introduce a \emph{chunk constraint} $E$ with the
following properties: $E$ is a quadratic polynomial on the coordinates
of $(v_i, c_i, c_{i-1})$ that is nonnegative on integral inputs, and
$E(v_i, c_i, c_{i-1}) = 0$ exactly when $v_i$ encodes the correct
chunk between configurations $c_{i-1}$ and $c_i$. Then all $t^\alpha$
chunks are correct if and only if there exist integer vectors
$v_1, \ldots, v_{t^\alpha}$ such that
$\sum_{i=1}^{t^\alpha} E(v_i, c_{i-1}, c_i) = 0$, so it suffices for
Arthur to check that this is the case.

Instead of working with $E$ directly, we express it using a bilinear
form $\Phi$, which is linear in each of its inputs, so that this
equation becomes $\sum_{i=1}^{t^\alpha} \Phi(y_i, y_i) = 0$ for
$y_i = (v_i, 1, c_{i-1}, c_i)$. We repeat $y_i$ in the inputs to
$\Phi$ to handle the quadratic terms in $E$ and add a $1$ to the
vector $(v_i, c_{i-1}, c_i)$ from before to handle any constant or
linear terms. Bilinear forms have a nice property in that they
distribute over sums in each of their inputs, so that 
evaluating $\Phi$ on linear combinations of vectors is the same as
taking a corresponding linear combination of evaluations of
$\Phi$---we use this to allow Arthur to efficiently check
constraints over many chunks.

So now Arthur's goal is to check that
$\sum_{i=1}^{t^\alpha} \Phi(y_i, y_i) = 0$ holds for some vectors
$y_i$ that are determined by Merlin's message, as we describe as
follows. The main idea is to encode the $y_i$'s using an
error-correcting code. We use the second tensor power $G^{\otimes 2}$
of a subset-sum error-correcting code $G$ that encodes
vectors of length $q$ as vectors of length
$L\leq q\cdot\mathsf{polylog}(q)$. This code has some useful properties, which are (stated roughly):
\begin{itemize}
\item \emph{distance}, which says that the encodings of any two distinct
  inputs differ in many positions,

\item \emph{local testability}, which says that we can check whether a table is
close to a codeword of $G^{\otimes 2}$ by checking that a random row
and column are codewords of $G$,

\item \emph{sparsity}, which says that relatively few distinct encoded
  entries depend on many chunk vectors, and

\item \emph{integrality}, which says that if an integer-valued table
  is close to a codeword, then it is close to a codeword that encodes
  integer vectors.  
\end{itemize}  
Distance and sparsity make use of \cite{TUZ07}, and local testability
makes use of \cite{Vid12}. The code $G$ is also \emph{systematic}, which means that
each entry of the input vector appears in the codeword at some
position. For each $i$, we fix a position $\sigma(i)\in[L]$ that contains the
$i$th entry of the input vector.

Write $t^\alpha = q^2$, and arrange the $t^\alpha$ chunks in a
$q\times q$ table $U$. We apply $G^{\otimes 2}$ to the table of
vectors $y_i$ corresponding to $U$ to get a table $Y$. Roughly, every
entry of $Y$ has the form $Y(\beta) = \sum_{i\in S_\beta} y_i$ for
some rectangle of chunks $S_\beta$ in $U$. In the protocol, we never
construct $Y$ explicitly; instead for some threshold $t^\kappa$ (where
we set $\kappa$ later) Merlin supplies the coordinates corresponding
to the chunk vectors $v_i$ in the ``expensive'' entries $Y(\beta)$ for
which $|S_\beta|\geq t^\kappa$ and Arthur computes any other entries
he needs himself. To compute an entry $Y(\beta)$, Arthur simulates the
computation corresponding to each of the chunks in $S_\beta$, starting
from the configurations that Merlin sent, constructs the corresponding
vectors $y_i$, and sums them. Intuitively we can afford to do this
because $G^{\otimes 2}$ is sparse, which means that there are few (at most
$O(t^\alpha\cdot\mathsf{polylog}(t)/t^\kappa)$)
distinct expensive entries. 

We also define a $t^\alpha\times t^\alpha$ matrix $Z$ as
$Z_{ij} = \Phi(y_i, y_j)$ for the vectors encoded by $Y$. So now we
can restate Arthur's goal as checking that $\text{tr}(Z) = 0$.

The protocol goes as follows:

\begin{enumerate}

\item Merlin sends the configurations $c_0, \ldots, c_{t^\alpha}$, the
  expensive entries of $Y$, and the matrix $Z$.

\item Arthur checks the following:

  \begin{itemize}

    \item $c_0$ and $c_{t^\alpha}$ are the start and
      accepting configurations, respectively,

    \item Merlin's $Y$-entries are integer vectors,

    \item $\text{tr}(Z) = 0$,

    \item a uniformly random row and column of $Y$ are codewords of $G$, and

    \item $\Phi(Y(\beta), Y(\gamma)) = \sum_{i\in S_\beta, j\in S_\gamma} Z_{ij}$ for uniformly random $\beta\in [L]^2$ and $\gamma\in [L]^2$,
    
  \end{itemize}  
  
  and accepts if and only if all checks pass. 
  
\end{enumerate}

For a sketch of soundness, suppose
$x\notin\lang$, and let $\widehat{Z}$ denote the matrix $Z$ that
cheating Merlin sends. Suppose $\text{tr}(\widehat{Z}) = 0$ and
Merlin's $Y$-entries are integer-valued (otherwise Arthur rejects). We
consider two cases:

\begin{enumerate}

\item $Y$ is not ``close'' to any codeword of $G^{\otimes 2}$

  In this case, by the local testability property of
  $G^{\otimes 2}$, with good probability Arthur's random row and
  column checks reject. 

\item $Y$ is ``close'' to some codeword of $G^{\otimes 2}$

  Since $Y$ is integer-valued and close to some codeword, by the
  integrality property of $G^{\otimes 2}$, $Y$ is close to some
  codeword encoding integer vectors $y_i$. Call this codeword
  $Y'$. Then since $x\notin L$, by the properties of the
  chunk constraint $E$, the matrix $Z$ defined as
  $Z_{ij} = \Phi(y_i, y_j)$ has positive trace, which implies that
  $\widehat{Z}\neq Z$.

  Using bilinearity of $\Phi$, we have
\begin{align*}
    \Phi(Y'(\beta), Y'(\gamma))
    &= \Phi\left(\sum_{i \in S_\beta} y_i,
                 \sum_{j \in S_\gamma} y_j\right)
    = \sum_{i \in S_\beta,\, j \in S_\gamma} \Phi(y_i,y_j) \\
    &= \sum_{i \in S_\beta,\, j \in S_\gamma} Z_{ij}
    = (G^{\otimes 4} Z)(\beta,\gamma).
\end{align*}
Arthur checks whether
$\Phi(Y(\beta), Y(\gamma)) = (G^{\otimes 4} Z)(\beta,\gamma)$ holds
at a uniformly random position $(\beta, \gamma)$. Since $Y$ is close
to $Y'$, the left hand side of this equation is close to the encoding
of $Z$, and the right-hand side is exactly the encoding of
$\widehat{Z}$. By the distance property of the code, these encodings
differ in many positions, so if $Y$ is sufficiently close to $Y'$,
Arthur's check rejects with good probability.
  
\end{enumerate}

More specifically, Arthur rejects with probability at least
$1/\mathsf{polylog}(t)$. We can amplify this to a constant by repeating the protocol
$\mathsf{polylog}(t)$ times.

Recall that we let $t^\alpha$ be the number of chunks and $t^\kappa$
be the threshold for an entry of $Y$ to be considered expensive. Very
roughly, the steps of the protocol that dominate the costs are (i)
Merlin sending $Z$, which costs $t^{2\alpha}$ bits, (ii) Merlin
sending the expensive entries of $Y$, which costs $t^{1-\kappa}$ bits,
and (iii) Arthur checking a row and column of $Y$, which takes
$t^{\alpha/2}\cdot t^\kappa\cdot t^{1-\alpha}$ time. Balancing these
three costs, we set $\alpha = 4/9$ and $\kappa = 1/9$, and we get that
Merlin's message length and Arthur's running time are both
$\widetilde{O}(t^{8/9}\cdot\poly(n, s))$.

\paragraph{Extending the construction.} Now we briefly discuss how to
extend this protocol to the protocol of \cref{thm:fast-ma}. The main
difference is that Merlin no longer sends the entire matrix $Z$. This
shortens Merlin's message and also allows us to break the computation
into more, shorter chunks, which makes it cheaper for Arthur to
compute entries of tables he needs.

Very roughly, now we divide the computation into more chunks (letting
$t^\alpha$ be the number of chunks again, now we set $\alpha = 3/4$
instead of $\alpha = 4/9$). Set $q=\Theta(\log t)$ and write
$t^\alpha=q^m$, so that $m=\Theta(\log t/\log\log t)$. We arrange the
chunks in an $m$-dimensional table $U$ and accordingly use the $m$th
tensor power $G^{\otimes m}$ of $G$ to encode the table of vectors
$y_i$ corresponding to $U$ to get a table $Y$. Using a
higher-dimensional code also lets Arthur be more efficient: previously
we had Arthur do row and column checks to check that $Y$ is close to a
codeword, and now the analogous line tests are much cheaper, since
each axis of $Y$ now only has $\mathsf{polylog}(t)$ entries, rather
than roughly $t^{\alpha/2}$ entries as before.

We define a $2m$-dimensional table $R_0$ as
$R_0(\beta, \gamma) = \Phi(Y(\beta), Y(\gamma))$, which is the
analogue of $Z$ here (we have $R_0 = G^{\otimes 2m} Z$), but Merlin
does not send $R_0$. Instead, now we also introduce a helpful sequence
of tables $R_1,\ldots,R_m$, where $R_j$ is a $2(m-j)$-dimensional table that we define using $R_{j-1}$ as follows:
\[
R_j(\beta,\gamma)=
\sum_{a\in[q]}R_{j-1}((\sigma(a),\beta),(\sigma(a),\gamma)).
\]
After $m$ steps, we get
$R_m = \text{tr}(Z) = \sum_{i = 1}^{t^\alpha}\Phi(y_i, y_i)$ (which is
an integer). The advantage of introducing these intermediate tables is that each entry of $R_j$
is a sum of only $q$ entries of $R_{j-1}$, so now instead
of computing a sum of $t^\alpha$ entries of $Z$, Arthur can check $m$ identities,
each of which is inexpensive to check at any given entry. Using bilinearity of $\Phi$,
we can show that if $Y$ is a codeword, then each $R_j$ is a codeword
of $G^{\otimes 2(m-j)}$.

Recall that Arthur's goal was to check that
$\sum_{i=1}^{t^\alpha} \Phi(y_i, y_i) = 0$ for some vectors $y_i$ determined by
Merlin's message, and previously we turned this goal into checking
that $\text{tr}(Z) = 0$. Now it suffices for him to check that the
identities defining the $R_j$ tables hold and
that $R_m = 0$.

As before, we never construct the tables explicitly; instead, Merlin
supplies the ``expensive'' entries of every table (except for $R_0$),
and Arthur computes any other entries that he needs. Again, this can
be done efficiently because the code is sparse. We have Arthur check
that each of the tables $Y, R_1, \ldots, R_{m-1}$ determined by
Merlin's message is close to a tensor codeword, which he can do by
reading only a few entries of the tables, using line tests, since the
code is locally testable. Again, we want to ensure $Y$ is close to a
codeword encoding integer vectors, since the chunk constraint is only
guaranteed to be nonnegative on integral inputs; to do this, we have
Arthur check that the entries of $Y$ supplied by Merlin are integers
and apply the integrality property of the code. By the code's distance
property, if the close-by codewords violate any of the table
identities, Arthur can detect this with good probability
by checking each of the identities at only a few random
positions. Finally, Arthur checks that $R_m = 0$ and accepts if and
only if all his checks pass.

To see roughly where the $3/4$ exponent comes from, now we use three
thresholds $t^\nu,t^\kappa,t^\rho$ to determine which entries of the
tables Merlin supplies and which Arthur computes himself. As before,
Arthur computes an entry of $Y$ himself if its support contains at
most $t^\kappa$ chunks. For the entries of $R_j$, Arthur has two ways
of computing an entry: he can compute it directly by simulating the
computations corresponding to the relevant chunks, which he does if
$q^j|S_\beta||S_\gamma|\leq t^\rho$, or he can compute it using
entries of $Y$, which he does if $q^j\leq t^\nu$. Merlin supplies the
entries that are too expensive to compute in either of these ways.

Using the sparsity property of the code, we can bound the cost of
Merlin sending the expensive entries of $Y$ by
$t^\alpha\cdot t^{1-\alpha}/t^\kappa = t^{1-\kappa}$ and the cost of
sending the expensive entries of the $R_j$ tables by
$t^{2\alpha}/(t^\nu\cdot t^\rho)$. The two ways in which Arthur
computes entries of the $R_j$ tables cost $t^\rho\cdot t^{1-\alpha}$
and $t^\nu\cdot t^\kappa\cdot t^{1-\alpha}$ time per entry,
respectively, and Arthur accesses $t^{o(1)}$ entries in total for the
line tests and the checks that the table identities hold. Setting
$\nu=\kappa=1-\alpha$ and $\rho=2(1-\alpha)$, the main costs of the
protocol are then $t^\alpha$, $t^{2\alpha}/t^{3(1-\alpha)}$, and
$t^{3(1-\alpha)}$, ignoring $t^{o(1)}$ factors.  To balance these
costs, we set $\alpha=3/4$, which gives a protocol where Merlin's
message length and Arthur's running time are both $t^{3/4+o(1)}$.

\subsection{Outline of the Paper}

We start out in \Cref{sec:prelims} by introducing some definitions. In
\Cref{sec:fast-ma}, we present our fast MA protocol. In
\Cref{sec:consequences}, we give applications of the protocol:
corollaries for $\sharpcsat$ and $\TQBF$, a fast MA protocol for
one-tape computations, and a superquadratic time-space lower bound on
$\MATIME[n]$.

\section{Preliminaries}\label{sec:prelims}
We assume the reader has basic familiarity with computational
complexity. Here we introduce (or recall) some particularly important notions and tools we use.

\begin{definition}[MA protocol]\label{def:ma}

  A Merlin-Arthur (MA) protocol for a language $\lang$ consists of a
  probabilistic verifier algorithm Arthur and a prover algorithm
  Merlin. On common input $x$, Merlin sends a message $\pi$, and Arthur
  tosses his random coins and accepts or rejects. The protocol
  satisfies completeness and soundness properties, namely:
\begin{itemize}
\item (Perfect completeness.) If $x\in\lang$, there is a message $\pi$ such that Arthur accepts on $(x, \pi)$ with probability $1$. 
\item (Soundness.) If $x\notin\lang$, for every message $\pi$, Arthur accepts $(x, \pi)$ with probability at most $1/3$.
\end{itemize}
We are interested in Arthur's running time, Merlin's message length,
the number of random bits Arthur has, and Merlin's running time. We
take Merlin and Arthur to be word RAM algorithms, and write $\MATIME[t]$ for the class of languages with an MA protocol whose
message length plus Arthur's running time is $O(t)$.

\end{definition}

We write $\DTISP[t(n), s(n)]$ for the class of languages decidable by
a time-$t(n)$, space-$s(n)$ deterministic Turing machine with
random-access input.
% Note that we can represent a configuration of
% such a Turing machine using $S = s+O(\log nt)$ bits, and there is a
% circuit of size $\softO(S)$ that takes in a configuration of the
% Turing machine and the input bit being read and outputs the next
% configuration.

\section{A Fast MA Protocol for Space-Bounded Computations}\label{sec:fast-ma}
In this section, we give our fast MA protocol. 

\begin{theorem}[Full version of \Cref{thm:fast-ma}]\label{thm:fast-ma-precise}

  Let $\lang\in\DTISP[t(n), s(n)]$ for a time-constructible
  $t(n)\ge n$. Let
  $S=s+O(\log nt)$ be the number of bits in a configuration of the
  Turing machine deciding $\lang$, and let $N=\max\{n,S^2\}$. For any
  $\eps > 0$, $\lang$ has an MA protocol where Merlin's message
  length and Arthur's running time are both
  \[
    \max\Bigl\{N,\; t^{3/4}N^{1/8}S^{1/2},\; \min\bigl\{t^{1/3}N^{2/3}S^{1/6},\,t^{2/3}N^{1/4}S^{1/3}\bigr\}\Bigr\}\,t^{\eps},
  \]
  Arthur uses $(2+\eps)\log t$ random bits, and Merlin's running time
  is $t^{49/48+\eps}n^{1/2}\poly(s+\log t)$.

\end{theorem}

Note that if $t=n^{\omega(1)}$ and $s=t^{o(1)}$, then $N$ and $S$ are
$t^{o(1)}$, so Merlin's message length and Arthur's running time are
bounded by $t^{3/4+\eps}$ and Merlin's running time is
$t^{49/48+\eps}$. At the end of \Cref{sec:complexities}, we show
that in this case the factor $t^{\eps}$ can be replaced by
$t^{o(1)}$, which gives \Cref{thm:fast-ma}.

\subsection{Setup}\label{sec:setup}

We use $[n]$ for $\{1,\dots,n\}$. In what follows, all vectors are vectors of integers
unless stated otherwise, and for vectors $y$ and $y'$ of the same length, we use $\langle y,y'\rangle$ for the usual inner
product. For a tuple $a=(a_1,\dots,a_m)$ and $0\le j<m$, we write
$a_{>j}$ for $(a_{j+1},\dots,a_m)$.

We may assume the following about the language
$\mathcal L\in\DTISP[t,s]$, the Turing machine $\mathcal{M}$ deciding $\lang$,
and the input $x$:

\begin{itemize}
\item A \emph{configuration} of $\mathcal{M}$ is a bit string of a fixed length $S=s+O(\log(nt))$; it includes the work tapes, the state, the head positions, a step counter, and an \emph{address register}, which stores the index of the input bit to be read in the next step. 
\item Let $H$ be the smallest power of $2$ with
  $H\ge\max(\sqrt n,\,S)$, and let $N=H^2$. We pad the input $x$,
  which is of length $n$, with zeros to length $N$ and
  view it as an $H\times H$ bit matrix $X$. The address register holds
  a pair $(a,b)\in[H]\times[H]$ in binary, and we may write ``the input bit at the
  address'' to mean $X_{ab}$. 
\item We pad $\mathcal{M}$'s computation so that it runs for exactly $T$ steps
  on every input of length $n$. We assume $\mathcal{M}$ halts in one of two
  configurations, the \emph{accepting} or the \emph{rejecting}
  configuration. We have $T=O(t)$, since each step of $\mathcal{M}$ is one
  application of the transition circuit below. We also assume $S\le H$
  (which holds by the choice of $H$), $T\ge T_0$ for a large constant
  $T_0$, and $N\le T$.
\item There is a circuit $\mathcal C$ containing only NAND gates, which we call the \emph{transition circuit}, with $S+1$ input wires and $S$ output wires and $g=\widetilde O(S)$ gates, such that for every configuration $c$ and bit $\beta$, $\mathcal C(c,\beta)$ is the configuration that follows $c$ when the input bit at the address stored in $c$ equals $\beta$. Both Arthur and Merlin can write down $\mathcal C$ in time $\widetilde O(S)$.
\end{itemize}
A \emph{run} of $B$ steps from a configuration $c$ is the sequence of configurations $C^0=c$, $C^k=\mathcal C(C^{k-1},\,X_{a_kb_k})$ for $k=1,\dots,B$, where $(a_k,b_k)$ is the address stored in $C^{k-1}$. Simulating a run costs $O(Bg)=\widetilde O(BS)$ arithmetic operations.

Our goal is to get a protocol where Merlin's message length and Arthur's running time are both
\[
  \tau \;:=\; \max\Bigl\{\,N,\;\; T^{3/4}N^{1/8}S^{1/2},\;\; \min\bigl\{T^{1/3}N^{2/3}S^{1/6},\,T^{2/3}N^{1/4}S^{1/3}\bigr\}\Bigr\},
\]
up to $T^{o(1)}$ factors. If $\tau\ge T$, then Arthur can simply simulate $\mathcal{M}$'s computation in time $T\polylog(T)\le \tau\polylog(T)$, and Merlin sends nothing. So we assume $\tau<T$ from now on.

We have Merlin divide the computation into $K := \tau/S$ chunks of
$B := T/K = TS/\tau$ steps each and send Arthur the configurations at the
boundaries of each chunk. We pretend that $K$ and $B$ are integers
(see the rounding remark below).

\begin{remark}\label{rem:rounding}
  In Section~\ref{sec:verify} we fix a number $q=\Theta(\log K)$ and
  require $K$ to be a power of $q$; we round $K$ up to the nearest
  power of $q$ and set $B=\lceil T/K\rceil$. We pad $\mathcal{M}$'s
  computation to exactly $KB\in[T,T+K]$ steps. Then every identity
  in~\eqref{eq:identities} holds up to a factor $O(q^2)=K^{o(1)}$,
  which the final $T^{o(1)}$ factor absorbs, so in what follows we can
  assume that $K$ and $B$ are integers.
\end{remark}

\subsection{A Reduction to an Algebraic Problem}

In the protocol, we have Merlin split $\mathcal{M}$'s computation into
chunks and send Arthur the configurations at the boundaries of these
chunks, and then Arthur would like to verify that these configurations
are correct. Here we describe how to reduce this problem of verifying
configurations to an algebraic problem of checking whether a sum of
polynomials corresponding to the chunks vanishes on some integral
point, that in some sense encodes $\mathcal{M}$'s computation history.

First we describe a way to encode chunks. Consider a chunk of $B$
steps starting from a configuration $c$, and let $C^0,\dots,C^B$ and
$(a_1,b_1),\dots,(a_B,b_B)$ be the configurations and addresses of the
run of $B$ steps from $c$, as defined in \Cref{sec:setup}. We
define a vector $v$ that we think of as encoding this chunk, which we
refer to as a \emph{chunk vector}, as follows:
\[
  v=(z^1,r^1,c^1,\;z^2,r^2,c^2,\;\dots,\;z^B,r^B,c^B)\in\{0,1\}^{d},\qquad d:=B(g+3H),
\]
where $z^k\in\{0,1\}^g$ lists the output values of the $g$ gates of
$\mathcal C$ at step $k$, $r^k\in\{0,1\}^{2H}$ is the unit vector with
a $1$ at position $(a_k,\,X_{a_kb_k})$, where positions are indexed by
$[H]\times\{0,1\}$, and $c^k\in\{0,1\}^H$ is the unit vector with a
$1$ at position $b_k$.

We refer to $u=(1,c,c')\in\Z^{2S+1}$ as the \emph{label} of the chunk,
and set $y=(v,u)\in\Z^{d+2S+1}$. The polynomials we introduce later
are in the coordinates of $y$. 

For each step $k$, we can identify each input wire of the transition
circuit with a linear form in $y$: the $S$ configuration inputs in
step $1$ are the coordinates of $c$, the configuration inputs in step
$k\ge 2$ are the output gates of step $k-1$, and for every $k$ the
input bit read in step $k$ is $\beta^k:=\sum_{a\in[H]}
r^k_{(a,1)}$. Each gate output at step $k$ is a coordinate of $z^k$.

\paragraph{The chunk constraint.} Now we define a quadratic polynomial
$E$ on the coordinates of $y$, which we call a \emph{chunk
  constraint}. The idea is to construct $E$ as a sum of polynomial
constraints, each of which is nonnegative on integral inputs and
vanishes exactly when some aspect of the chunk computation is correct;
then on integral inputs $E$ vanishes exactly when the entire chunk
computation is correct.

For an integer variable $w$, let $b(w):=w(w-1)$. On integers,
$b(w)\ge 0$, with equality exactly when $w\in\{0,1\}$. We define a
``NAND constraint'' that we use to enforce that the NAND gates in the
transition circuit are evaluated correctly at each step of the chunk
computation:

\begin{lemma}[NAND constraint]\label{lem:nand}
  For integers $w_1,w_2,z$ the polynomial
  \[
    \gamma(w_1,w_2,z):=b(w_1)+b(w_2)+b(w_1+w_2+2z-2)
  \]
  is nonnegative, and it is zero exactly when $w_1,w_2\in\{0,1\}$ and $z=\NAND(w_1,w_2)$.
\end{lemma}

\begin{proof}
  Each summand is $b$ of an integer, so $\gamma\ge0$. If $\gamma=0$,
  then all of the summands are $0$, so $w_1,w_2\in\{0,1\}$ and
  $w_1+w_2+2z-2\in\{0,1\}$. Put $\sigma=w_1+w_2\in\{0,1,2\}$; then
  $2z\in\{2-\sigma,3-\sigma\}$. If $\sigma\le1$ the only even number
  in $\{2-\sigma,3-\sigma\}$ is $2$, so $z=1$; if $\sigma=2$ the set
  is $\{0,1\}$, so $z=0$. In both cases
  $z=\NAND(w_1,w_2)$. Conversely, if $w_1,w_2$ are bits and
  $z=\NAND(w_1,w_2)$, then $w_1+w_2+2z-2$ equals $0$ when $\sigma=2$
  and $z=0$, and equals $\sigma\in\{0,1\}$ when $\sigma\le1$ and
  $z=1$; so all of the summands are $0$.
\end{proof}

Next we define a ``lookup constraint'' that we use to enforce that, at
each timestep $k$, the input bit encoded by $r^k$ agrees with the
value of the input at the address encoded by $r^k$ and $c^k$. Define
the matrix $J_X\in\{0,1\}^{2H\times H}$, where rows are indexed by
$(a,o)\in[H]\times\{0,1\}$ (we think of $o$ as a claimed value of
$X_{ab}$) and columns by $b\in[H]$, by $(J_X)_{(a,o),b}=1$ if
$o\neq X_{ab}$ and $0$ otherwise. For an integer vector $w$, define
\[
  \Psi(w):=\sum_j b(w_j)\;+\;2\Big(\sum_j w_j-1\Big)^{2},
\]
and for $r\in\Z^{2H}$, $c\in\Z^H$ define
\[
  \Lambda(r,c):=(2H+1)\big(\Psi(r)+\Psi(c)\big)+2\,r^{\mathsf T}J_Xc .
\]

\begin{lemma}[Lookup constraint]\label{lem:lookup}
  For all integer vectors $r\in\Z^{2H}$, $c\in\Z^H$, $\Lambda(r,c)$ is
  a nonnegative integer, and is zero exactly when $r$ is the unit
  vector at some position $(a,o)$, $c$ is the unit vector at some
  position $b$, and $o=X_{ab}$.
\end{lemma}

\begin{proof}
We use three claims:

\begin{claim}\label{clm:lookup1}
  $\Psi(w)$ is a nonnegative even integer, and $\Psi(w)=0$ exactly when $w$ is a unit vector.
\end{claim}  
\begin{proof}[Proof of \cref{clm:lookup1}]
  Each $w_j(w_j-1)$ is a product of two consecutive integers, hence even and nonnegative, and the last term is twice a square. $\Psi(w)=0$ forces every $w_j\in\{0,1\}$ and $\sum_jw_j=1$.
\end{proof}  

\begin{claim}\label{clm:lookup2}
  We have $\|w\|^2\le\Psi(w)+1$.
\end{claim}  
\begin{proof}[Proof of \cref{clm:lookup2}]
  Let $\sigma=\sum_jw_j$. Since $\sum_jw_j(w_j-1)=\|w\|^2-\sigma$,
\[
  \Psi(w)+1-\|w\|^2 \;=\; 2(\sigma-1)^2-\sigma+1 \;=\; (\sigma-1)(2\sigma-3),
\]
which is nonnegative for every integer $\sigma$ (both factors are $\le0$ when $\sigma\le1$ and $>0$ when $\sigma\ge2$).
\end{proof}

\begin{claim}\label{clm:lookup3}
  We have $|r^{\mathsf T}J_Xc|\le H\|r\|\|c\|$.
\end{claim}
\begin{proof}[Proof of \cref{clm:lookup3}]
  For each pair $(a,b)$ exactly one $o$ has $o\ne X_{ab}$, so $J_X$ has exactly $H^2$ nonzero entries, all equal to $1$; hence its Frobenius norm is $H$, and the operator norm is at most the Frobenius norm.
\end{proof}  

Now let $\Delta:=\Psi(r)+\Psi(c)$, a nonnegative even integer. By
\cref{clm:lookup2} and the inequality
$\sqrt{\alpha\beta}\le(\alpha+\beta)/2$,
\[
  \|r\|\|c\|\le\sqrt{(\Psi(r)+1)(\Psi(c)+1)}\le\frac{\Delta+2}{2},
\]
so by \cref{clm:lookup3}, $2|r^{\mathsf T}J_Xc|\le H(\Delta+2)$ and therefore
\[
  \Lambda(r,c)\;\ge\;(2H+1)\Delta-H(\Delta+2)\;=\;(H+1)\Delta-2H .
\]
By \cref{clm:lookup1}, $\Delta$ is a nonnegative even integer. If $\Delta>0$
then $\Delta\ge2$, so $\Lambda\ge 2$. If $\Delta=0$ then \cref{clm:lookup1}
implies that $r,c$ are unit vectors at positions $(a,o)$ and $b$, and
then $\Lambda(r,c)=2(J_X)_{(a,o),b}=2[o\ne X_{ab}]\ge0$, with
equality exactly when $o=X_{ab}$.
\end{proof}

The NAND and lookup constraints enforce that the gates of the
transition circuit are evaluated correctly and that the input bits
encoded in the chunk vector agree with the values of the input at the
addresses encoded in the chunk vector, respectively. What's left is to
enforce that these addresses agree with those stored in the
configurations and that the configuration at the end of the chunk
agrees with the configuration that Merlin sent. We call these
additional constraints \emph{address ties} and \emph{end ties},
respectively, and obtain the chunk constraint by summing all four types
of constraints:

\begin{definition}[Chunk constraint]\label{defn:chunk-constraint}

  We define the chunk constraint as the polynomial $E(v,c,c')$
  in the variables $v\in\Z^d$ and $c,c'\in\Z^S$ that is the sum of the
  following terms, each of which is a sum of products of two linear
  forms in $y=(v,1,c,c')$:
\begin{enumerate}[nosep,label=(\roman*)]
\item for every step $k$ and every gate of $\mathcal C$ with input wires $w_1,w_2$ and output $z$, $\gamma(w_1,w_2,z)$;
\item for every step $k$, $\Lambda(r^k,c^k)$;
\item (Address ties.) for every step $k$ and every $i\in[\log H]$,
  $\big(w-\sum_{a,o}\mathrm{bit}_i(a)\,r^k_{(a,o)}\big)^2+\big(w'-\sum_b\mathrm{bit}_i(b)\,c^k_b\big)^2$,
  where $w$ and $w'$ are the wires holding the $i$-th bits of the row and column addresses in $C^{k-1}$, and $\mathrm{bit}_i(a)\in\{0,1\}$ is the $i$-th bit of the integer $a$;
\item (End ties.) $\sum_{i\in[S]}\big(z^B_{\mathrm{out}(i)}-c'_i\big)^2$, where $\mathrm{out}(i)$ is the output gate of $\mathcal C$ that produces configuration bit $i$.
\end{enumerate}

\end{definition}  

Now we show that the chunk constraint $E$ has the desired properties,
i.e., $E$ is nonnegative on integral inputs and
$E(v_i, c_{i-1}, c_i) = 0$ exactly when $v_i$ encodes the correct
chunk between configurations $c_{i-1}$ and $c_i$. We also show how to
represent $E$ using a bilinear form $\Phi$ (i.e., linear in each of
its inputs), which we use instead of $E$ directly, and bound the costs
of evaluating $\Phi$. Working with $\Phi$ will later allow Arthur to
efficiently check chunk constraints over many chunks at once.

\begin{lemma}[Properties of the chunk constraint]\label{lem:chunk}
  Let $c,c'$ be configurations (bit strings of length $S$) and
  $v\in\Z^d$. We have the following:
  \begin{enumerate}[nosep,label=(\alph*)]
  \item $E(v,c,c')$ is a nonnegative integer.
  \item $E(v,c,c')=0$ if and only if the run of $B$ steps from $c$ ends at $c'$ and $v$ is its chunk vector.
  \item There are linear maps $f,f':\Z^{d+2S+1}\to\Z^{F}$ with
    $F=O(B(g+H))=\widetilde O(BH)$ such that, writing
    $\Phi(y,y'):=\langle f(y),f'(y')\rangle$ (a bilinear form), we
    have $\Phi(y,y)=E(v,c,c')$ for $y=(v,1,c,c')$.
  \item (Costs.) Given access to $X$, $\Phi(y,y')$ for arbitrary
    $y,y'$ costs $O(d+BN)=O(BN)$ operations, $\Phi(y,y')$ for two
    chunk vectors costs $\widetilde O(BS)$, and $f(y)$ and $f'(y)$ cost
    $O(d+BN)$ for arbitrary $y$ and $O(d)$ for a chunk vector.
  \end{enumerate}
\end{lemma}

\begin{proof}

We prove each part:
  
\begin{itemize}
    
\item[(a)] Every term is nonnegative on integers: we have that
$\gamma$ is nonnegative by Lemma~\ref{lem:nand} and that $\Lambda$ is
nonnegative by Lemma~\ref{lem:lookup}, and the address and end ties
are sums of squares.

\item[(b)] If the run from $c$ ends at $c'$ and $v$ is its chunk vector,
  every term is zero: the gates are correct and the wires are bits, so
  (i) is $0$ by Lemma~\ref{lem:nand}; $r^k,c^k$ are the unit vectors
  at $(a_k,X_{a_kb_k})$ and $b_k$, so (ii) is $0$ by
  Lemma~\ref{lem:lookup}; the address ties are $0$ because the address
  wires of $C^{k-1}$ hold the bits of $(a_k,b_k)$; the end ties are
  $0$ because $C^B=c'$.

  Conversely suppose $E=0$, so every term is zero. We show by
  induction on $k$ that the configuration input wires of step $k$ hold
  the bits of $C^{k-1}$ and that $z^k$ is the correct gate vector of
  step $k$. For $k=1$ the configuration inputs are the coordinates of
  $c=C^0$. Assume the inputs of step $k$ hold $C^{k-1}$. By
  Lemma~\ref{lem:lookup}, $r^k$ is the unit vector at some $(a,o)$ and
  $c^k$ the unit vector at some $b$, with $o=X_{ab}$. The address ties
  then say that the address wires of $C^{k-1}$ hold the bits of $a$
  and of $b$; that is, $(a,b)=(a_k,b_k)$. Hence the read-bit wire
  $\beta^k=\sum_ar^k_{(a,1)}=o=X_{a_kb_k}$ is the correct input
  bit. Now go through the gates of $\mathcal C$ in topological order:
  each gate's inputs are bits with the correct values, so by
  Lemma~\ref{lem:nand} its output is the correct bit. Thus $z^k$ is
  the correct gate vector and the output gates hold $C^k$, which are
  the configuration inputs of step $k+1$. After step $B$ the output
  gates hold $C^B$, and the end ties force $C^B=c'$. So $v$ is the
  chunk vector of the run and the run ends at $c'$.

\item[(c)] Since $y$ has a coordinate equal to $1$, every constant is
  a linear form in $y$, and recall that the value of each wire can be
  expressed as a linear form in $y$. We write each term of $E$ as a
  sum of products of two linear forms in $y$:
  \begin{itemize}[nosep]
  \item \emph{Gates.} Each $\gamma(w_1,w_2,z)$ is a sum of three terms
    of the form $b(\ell)=\ell\cdot(\ell-1)$, where $\ell$ is a linear
    form. This gives $3g$ products per step.
  \item \emph{Lookups.} We have
    $\Psi(r^k)=\sum_jr^k_j\cdot(r^k_j-1)+2\big(\sum_jr^k_j-1\big)\cdot\big(\sum_jr^k_j-1\big)$,
    which is $2H+1$ products, and similarly $\Psi(c^k)$ is $H+1$
    products. The cross term is
    $(r^k)^{\mathsf T}J_Xc^k=\sum_{(a,o)}r^k_{(a,o)}\cdot(J_Xc^k)_{(a,o)}$,
    where $(J_Xc^k)_{(a,o)}=\sum_b(J_X)_{(a,o),b}\,c^k_b$ is a linear
    form in $c^k$; this is $2H$ products. So $\Lambda(r^k,c^k)$ gives
    $5H+2$ products per step (the constant factors $2H+1$ and $2$ are
    absorbed into the first form of each product).
  \item \emph{Address ties and end ties.} Each square is a product
    $\ell\cdot\ell$. This gives $2\log H$ products per step, plus $S$
    products for the end ties.
  \end{itemize}
  List all of these products as $\ell_1\ell'_1,\dots,\ell_F\ell'_F$,
  and define $f(y):=(\ell_1(y),\dots,\ell_F(y))$ and
  $f'(y):=(\ell'_1(y),\dots,\ell'_F(y))$. Then
  $\Phi(y,y)=\sum_{i\le F}\ell_i(y)\,\ell'_i(y)=E(v,c,c')$. The number of
  products is $F=B(3g+5H+2+2\log H)+S=O(B(g+H))$, since $S\le H$.

\item[(d)] Every linear form in part (c) has $O(1)$ nonzero
  coefficients, except for the following forms at each step $k$: the
  sums $\sum_jr^k_j$ and $\sum_jc^k_j$, the read bit $\beta^k$, the
  $2\log H$ address sums (each with $O(H)$ coefficients), and the $2H$
  forms $(J_Xc^k)_{(a,o)}$.

  For arbitrary $y$, computing $J_Xc^k$ costs $O(H^2)=O(N)$ by reading
  $X$, and the other forms at step $k$ cost $O(g+H\log H)$. So $f(y)$
  and $f'(y)$ cost $O(d+BN)$, and then
  $\Phi(y,y')=\langle f(y),f'(y')\rangle$ costs a further $O(F)=O(d)$.

  For a chunk vector $y$, where $r^k$ and $c^k$ are given by their
  positions $(a_k,o_k)$ and $b_k$, each of these forms costs $O(1)$
  (for example, $(J_Xc^k)_{(a,o)}=[o\ne X_{ab_k}]$), so $f(y)$ and
  $f'(y)$ cost $O(F)=O(d)$. For two chunk vectors $y,y'$, only $O(1)$
  of the lookup products at each step are nonzero (the cross term is
  the single entry $[o_k\ne X_{a_kb'_k}]$, where $b'_k$ is the column
  position at step $k$ in $y'$), so $\Phi(y,y')$ costs
  $O(B(g+\log H)+S)=\widetilde O(BS)$.

\end{itemize}
\end{proof}
  
We combine the chunk constraints for all $K$ chunks into an equation,
such that the configurations $c_0,\dots,c_K$ that Merlin sends are
correct exactly when this equation has an integer solution:

\begin{corollary}\label{cor:master}
  Let $c_0,\dots,c_K$ be configurations, where $c_0$ is the
  start configuration of $\mathcal{M}$ on $x$ and $c_K$ is
  the accepting configuration. For $i\in[K]$ and
  $v_i\in\Z^d$, let $u_i=(1,c_{i-1},c_i)$ and $y_i=(v_i,u_i)$. Then
  the equation
  \begin{equation}\label{eq:master}
    \sum_{i=1}^K\Phi(y_i,y_i)=0
  \end{equation}
  has a solution $v_1,\dots,v_K\in\Z^d$ if and only if, for
  every $i\in[K]$, $c_i$ is the configuration of $\mathcal{M}$
  on $x$ after $iB$ steps. In particular, if \eqref{eq:master} has an
  integer solution, then $\mathcal{M}$ accepts $x$.
\end{corollary}

\begin{proof}
  By \cref{lem:chunk}(c), we have
  $\Phi(y_i,y_i)=E(v_i,c_{i-1},c_i)$, which is a nonnegative integer
  by \cref{lem:chunk}(a). So \eqref{eq:master} holds if and only if
  $E(v_i,c_{i-1},c_i)=0$ for every $i$. By \cref{lem:chunk}(b), there
  are such $v_1,\dots,v_K$ if and only if, for every $i$, the
  run of $B$ steps from $c_{i-1}$ ends at $c_i$ (take $v_i$ to be the
  chunk vector of this run). Since $c_0$ is the start configuration,
  by induction on $i$ this holds if and only if every $c_i$ is the
  configuration of $\mathcal{M}$ on $x$ after $iB$ steps. Finally,
  $\mathcal{M}$ runs for exactly $KB$ steps, so if
  $c_K$ is both the accepting configuration and the
  configuration after $KB$ steps, then $\mathcal{M}$ accepts
  $x$.
\end{proof}

\subsection{The Code}\label{sec:code}

Arthur's goal is to check that \eqref{eq:master} holds for some
vectors $y_i$ determined by Merlin's message. Merlin cannot send
these vectors directly, since this would be too expensive, so the idea
is instead to encode them using an error-correcting code. In this
section we describe the code that we use. 
% three properties: its codeword entries are sums of a few source
% entries, so that Arthur can compute an entry by simulating only a few
% chunks; nearby codewords have \emph{integer} sources, so that a
% cheating Merlin cannot exploit non-integer solutions
% of~\eqref{eq:master}; and we can test its tensor powers using line
% tests.

\begin{definition}[Subset-sum code]
  A \emph{subset-sum code} on $[q]$ of \emph{block length} $L$ is a
  list $S_1,\dots,S_L$ of nonempty subsets of $[q]$, called
  \emph{supports}. For any abelian group $\mathcal A$ it defines the
  \emph{encoding map}
  \[
    G:\mathcal A^{q}\to\mathcal A^{L},\qquad G(z)_\ell=\sum_{j\in S_\ell}z_j .
  \]
  We call a vector in the image of $G$ a \emph{codeword} (over
  $\mathcal A$). The code is \emph{systematic} if for every $j\in[q]$
  some support equals $\{j\}$ (that is, every entry of $z$ appears as
  an entry of $G(z)$); we fix one such index and call it $\sigma(j)$,
  the \emph{systematic position} of $j$, so that
  $G(z)_{\sigma(j)}=z_j$.
\end{definition}
Subset-sum codes have the following useful properties: every entry of
a codeword $G(z)$ is a sum of entries of the input vector $z$ (so
Arthur can compute an entry himself by simulating a few chunks), and
the encoding is defined over every abelian group (which we use to
force the vectors that Merlin encodes to be integral). We will
consider the groups $\Z$, $\Z^d$, $\Q^d$, and $\Q/\Z$.

For $\ell\in[L]$, we write $\key(\ell)$ for the least
$\ell'\in[L]$ with $S_{\ell'}=S_\ell$, and we call $\key(\ell)$ the
\emph{key} of the coordinate $\ell$. A codeword is determined by its
values at the keys. The following lemma gives the code that we use:

\begin{lemma}\label{lem:code}
  For every integer $q\ge2$, there is a systematic subset-sum code $G$
  on $[q]$ of block length $L\le q\,\polylog(q)$, where $L$ is a
  power of two, with the following properties, where $\delta:=q/L$:
  \begin{enumerate}[nosep,label=(\alph*)]
  \item (Sparsity.) The distinct supports have total size at most $L$, i.e., $\sum_{\ell\,:\,\key(\ell)=\ell}|S_\ell|\le L$.
  \item (Distance.) For every abelian group $\mathcal A$ and every nonzero $z\in\mathcal A^q$, the codeword $G(z)$ has at least $q=\delta L$ nonzero coordinates.
  \end{enumerate}
  Moreover, we can compute the map $\ell\mapsto\key(\ell)$ and all of the distinct supports in time $q\,\polylog(q)$.
\end{lemma}

We defer the proof to Appendix~\ref{app:subset-sum}. From now on, we use $G$ to denote the
code of \cref{lem:code}, and $\delta=q/L$.

We now introduce tensor powers of $G$. For $r\ge1$, a \emph{word}
(over $\mathcal A$) is a function $Y:[L]^r\to\mathcal A$. For two
words $Y,Y'$ on $[L]^r$, we write $\dist(Y,Y')$ for the fraction of
points $\alpha\in[L]^r$ with $Y(\alpha)\ne Y'(\alpha)$.

\begin{definition}[Tensor code and lines]
  For $r\ge1$ and $\alpha\in[L]^r$, let
  $\src(\alpha):=S_{\alpha_1}\times\cdots\times
  S_{\alpha_r}\subseteq[q]^r$ and
  $\key(\alpha):=(\key(\alpha_1),\dots,\key(\alpha_r))$. The
  \emph{$r$-fold tensor encoding} of $z\in\mathcal A^{[q]^r}$ is the word
  \[
    (G^{\otimes r}z)(\alpha):=\sum_{p\in\src(\alpha)}z_p \qquad(\alpha\in[L]^r),
  \]
  and a \emph{tensor codeword} (over $\mathcal A$) is a word of this
  form; we call $z$ its \emph{source} (the source is unique, since $G$
  is systematic). For a word $Y$ over $\Q^d$, we write $\dist(Y,G^{\otimes r})$
  for the minimum of $\dist(Y,Y')$ over all tensor codewords $Y'$
  over $\Q^d$. For a word $Y$, an axis $i\in[r]$ and a point
  $\alpha\in[L]^r$, the \emph{line} of $Y$ through $\alpha$ along axis
  $i$ is the vector in $\mathcal A^{L}$ obtained by letting the $i$-th
  coordinate of $\alpha$ range over $[L]$ and keeping the others
  fixed.
\end{definition}

Equivalently, we obtain $G^{\otimes r}z$ from $z$ by applying $G$
along each of the $r$ axes in turn (in any order). The following lemma
gives the properties of the tensor code that we use: the tensor
codewords are exactly the words whose lines are all codewords of $G$,
the distance of $G$ carries over to $G^{\otimes r}$, and a tensor
codeword that is close to an integral word encodes an integral vector.

\begin{lemma}[Tensor facts]\label{lem:tensor}
  Let $r\ge1$, and let $\mathcal A$ be an abelian group. We have the following:
  \begin{enumerate}[nosep,label=(\alph*)]
  \item Every line of a tensor codeword over $\mathcal A$ is a codeword of $G$ over $\mathcal A$.
  \item Conversely, a word over $\mathcal A$ all of whose lines (along all axes, through all points) are codewords of $G$ is a tensor codeword.
  \item (Systematic slices.) If $Y=G^{\otimes r}z$ and $j\in[q]$, then the word $\beta\mapsto Y(\sigma(j),\beta)$ on $[L]^{r-1}$ equals $G^{\otimes(r-1)}$ applied to the slice $\beta'\mapsto z(j,\beta')$; the same holds for any axis.
  \item (Distance.) If $z\in\mathcal A^{[q]^r}$ is nonzero then $G^{\otimes r}z$ has at least $\delta^rL^r$ nonzero entries.
  \item (Integrality.) If $W\in\Z^{[L]^r}$ and $Y=G^{\otimes r}z$ with $z\in\Q^{[q]^r}$ satisfy $\dist(W,Y)<\delta^r$, then $z\in\Z^{[q]^r}$. The same holds entrywise for $\Z^d$-valued words.
  \end{enumerate}
\end{lemma}
\begin{proof}
We prove each part:
\begin{itemize}

\item[(a)] Apply $G$ along axis $i$ last: the lines along axis $i$ are then $G$ applied to vectors in $\mathcal A^q$.

\item[(b)] We do induction on $r$. The base case $r=1$ follows from the
assumption. For $r\ge2$ and each $\ell\in[L]$, the slice
$Y(\ell,\cdot)$ on axes $2,\dots,r$ has all its lines in $G$, so by
the induction hypothesis $Y(\ell,\cdot)=G^{\otimes(r-1)}z_\ell$ for
some $z_\ell\in\mathcal A^{[q]^{r-1}}$. Since $G$ is systematic, we
can recover the source entries as
$z_\ell(\beta')=Y(\ell,\sigma(\beta'))$, where
$\sigma(\beta')=(\sigma(\beta'_1),\dots)$. For each
$\beta\in[L]^{r-1}$ the axis-$1$ line $\ell\mapsto Y(\ell,\beta)$ is
in $G$, so $Y(\ell,\beta)=\sum_{j\in S_\ell}Y(\sigma(j),\beta)$ (since
$G$ is systematic). Define
$z(j,\beta'):=Y(\sigma(j),\sigma(\beta'))$. Then we have
\[
  Y(\ell,\beta)=\sum_{j\in S_\ell}Y(\sigma(j),\beta)=\sum_{j\in S_\ell}\big(G^{\otimes(r-1)}z_{\sigma(j)}\big)(\beta)
  =\sum_{j\in S_\ell}\ \sum_{\beta'\in\src(\beta)}z(j,\beta')=(G^{\otimes r}z)(\ell,\beta).
\]

\item[(c)] This is immediate from the definition, since $\src(\sigma(j),\beta)=\{j\}\times\src(\beta)$.

\item[(d)] We do induction on $r$. The base case $r=1$ is
  \cref{lem:code}(b). For $r\ge2$, pick $j$ with the slice
  $z(j,\cdot)\ne0$. By the induction hypothesis,
  $Y':=G^{\otimes(r-1)}$ applied to that slice has at least
  $\delta^{r-1}L^{r-1}$ nonzero entries $\beta$. Now we apply $G$
  along axis $1$ to complete the encoding.  For each such $\beta$, the
  vector $(z'(j',\beta))_{j'\in[q]}$, where $z'$ is obtained by
  encoding $z$ along axes $2,\ldots,r$, is nonzero because its $j$-th
  entry is $Y'(\beta)$. By \cref{lem:code}(b), applying $G$ to this
  vector gives at least $q$ nonzero entries. Thus, $G^{\otimes r}z$
  has at least $q\delta^{r-1}L^{r-1}=\delta^rL^r$ nonzero entries.

\item[(e)] We reduce $z$ modulo $\Z$ to $\bar
  z\in(\Q/\Z)^{[q]^r}$. Since $G^{\otimes r}$ has integer
  coefficients, $G^{\otimes r}\bar z$ equals $Y$ reduced modulo
  $\mathbb Z$, and so is nonzero exactly at the non-integer entries of
  $Y$. If $\bar z\ne0$ then by part (d) over the group $\Q/\Z$, $Y$
  has at least $\delta^rL^r$ non-integral entries, and $W$ (which is
  integral) differs from $Y$ there, so $\dist(W,Y)\ge\delta^r$, a
  contradiction. Thus, $\bar z=0$. For $\Z^d$-valued words, we apply
  this argument to each coordinate (and use that the distance of a
  coordinate word is at most the distance of the vector word).

\end{itemize}
\end{proof}

Now we describe a test for detecting whether a word is far
from every tensor codeword:

\begin{definition}[Line test]\label{def:line-test}
  For a word $Y$ on $[L]^r$ over $\Q^d$, the line test picks a uniformly random point $\alpha\in[L]^r$ and accepts if all $r$ lines of $Y$ through $\alpha$ are codewords of $G$ over $\Q^d$.
\end{definition}

\begin{proposition}\label{prop:line-cost}
  We can check whether a vector $y\in(\Q^d)^L$ is a codeword of $G$
  using $O(Ld)$ operations. In particular, one run of the line test on
  a word on $[L]^r$ over $\Q^d$ costs $O(rLd)$ operations.
\end{proposition}

\begin{proof}
  Let $z_j:=y_{\sigma(j)}$ for $j\in[q]$. If $y$ is a codeword, then
  $y=G(z)$, since $G$ is systematic. So it suffices to compute $G(z)$
  and compare the result with $y$. To compute $G(z)$, we compute the
  sum $\sum_{j\in S_\ell}z_j$ once for each distinct support $S_\ell$,
  and copy it to every coordinate with the same key. By
  \cref{lem:code}(a), this takes $O(L)$ additions of vectors in
  $\Q^d$, which is $O(Ld)$ operations. The line test checks $r$
  lines, each of which is a vector in $(\Q^d)^L$.
\end{proof}

For $r\ge1$, let $\kappa_r:=4(2r)^8/\delta^{7r}$. Note that
$\kappa_r\ge1$ and that $\kappa_r$ is nondecreasing in $r$, since
$\delta\le1$.

\begin{lemma}[Lines detect distance]\label{lem:robust}
  Let $r\ge1$, and let $Y$ be a word on $[L]^r$ over $\Q^d$. If the line test rejects $Y$ with probability $\eta$, then we have
  \[
    \dist(Y,G^{\otimes r})\le \kappa_r\,\eta.
  \]
\end{lemma}
We defer the proof to Appendix~\ref{app:subset-sum}
(\cref{lem:robust-field}).

\subsection{How to Verify \cref{eq:master}}\label{sec:verify}

Now we describe how to use the tensor code to allow Arthur to verify
efficiently that \cref{eq:master} has an integer solution. The idea is to arrange
the vectors $y_i$ in a table and encode this to get a table $Y$, then
introduce a sequence of useful tables derived from $Y$. We give a test
that queries only $K^{o(1)}$ entries of these tables such that the
correct tables always pass, and if \cref{eq:master} has no integer
solution, then every choice of tables fails with good probability. In
the protocol, we never construct these tables explicitly, so next in
\cref{sec:access} we explain how Arthur can access entries of the
tables efficiently.

% We now describe how to construct a family of tables using the encoding
% of $v$, together with a procedure that Arthur can run, assuming he has
% oracle access to the tables (we explain how Arthur actually accesses
% the tables later), with the following guarantees: (i) the honest
% tables always pass, (ii) if~\eqref{eq:master} has no integer solution,
% then every choice of tables fails with probability at least
% $K^{-o(1)}$, and (iii) Arthur only makes $K^{o(1)}$ queries to the
% tables.

We set $q:=\lceil\log_2K\rceil$ and $m:=\log_qK$, so that $K=q^m$ (we
assume $m\ge2$, which holds for large $T$), and identify $[K]$ with
$[q]^m$, so that chunks are indexed by $p\in[q]^m$. Fix vectors $v_p\in\Z^d$ for $p\in[q]^m$ (we think of
$v_p$ as a claimed chunk vector for chunk $p$), and recall that $u_p$
is the label of chunk $p$ and $y_p=(v_p,u_p)\in\Z^{d+2S+1}$. Write
$v=(v_p)_{p\in[q]^m}$, and similarly $u$ and $y$, and let
\[
  U:=G^{\otimes m}u,\qquad W:=G^{\otimes m}v,\qquad Y(\alpha):=(W(\alpha),U(\alpha))\in\Z^{d+2S+1}\quad(\alpha\in[L]^m).
\]
So $U$ is the encoding of the labels (which Arthur can compute himself
from the configurations $c_0,\dots,c_K$), $W$ is the encoding of the
vectors $v_p$, and $Y=G^{\otimes m}y$. For $h\in[q]^j$ and
$\alpha\in[L]^{m-j}$, we write
$\sigma(h)\alpha:=(\sigma(h_1),\dots,\sigma(h_j),\alpha_1,\dots,\alpha_{m-j})\in[L]^m$
(systematic positions in the first $j$ coordinates).

\begin{definition}[Honest tables]\label{def:honest}
  For $0\le j\le m$ and $\alpha,\beta\in[L]^{m-j}$, let
  \[
    R_j(\alpha,\beta):=\sum_{h\in[q]^j}\Phi\big(Y(\sigma(h)\alpha),\,Y(\sigma(h)\beta)\big).
  \]
  In particular, $R_0(\alpha,\beta)=\Phi(Y(\alpha),Y(\beta))$ for
  $\alpha,\beta\in[L]^m$, and $R_m$ is an integer. We call
  $W,R_0,\dots,R_{m-1}$ the \emph{honest tables} constructed from $v$.
\end{definition}
For $h\in[q]^j$ and $\alpha'\in[q]^{m-j}$, we write
$h\alpha'\in[q]^m$ for their concatenation. For $0\le j\le m-1$ and
$\alpha',\beta'\in[q]^{m-j}$, let
\[
  Z_j(\alpha',\beta'):=\sum_{h\in[q]^j}\Phi(y_{h\alpha'},y_{h\beta'}).
\]

The following lemma says that each $R_j$ is a tensor codeword, that
we obtain $R_j$ from $R_{j-1}$ by summing over the systematic
positions of one pair of axes, and that $R_m$ is the left-hand side
of~\eqref{eq:master}.

\begin{lemma}[Properties of honest tables]\label{lem:honest}
  We have the following:
  \begin{enumerate}[nosep,label=(\alph*)]
  \item For $0\le j\le m-1$, we have $R_j=G^{\otimes2(m-j)}Z_j$. In
    particular, $R_j$ is a tensor codeword on $2(m-j)$ axes.
  \item (Trace identity.) For $1\le j\le m$ and all $\alpha,\beta\in[L]^{m-j}$, we have
    \begin{equation}\label{eq:trace}
      R_j(\alpha,\beta)=\sum_{\ell\in[q]}R_{j-1}\big(\sigma(\ell)\alpha,\;\sigma(\ell)\beta\big).
    \end{equation}
  \item We have $R_m=\sum_{p\in[q]^m}\Phi(y_p,y_p)$.
  \end{enumerate}
\end{lemma}

\begin{proof}
  We use the following fact:

  \begin{fact}\label{fact:Y-sys}
    For $0\le j\le m$, $h\in[q]^j$ and $\alpha\in[L]^{m-j}$, we have
    \[
      Y(\sigma(h)\alpha)=\sum_{\alpha'\in\src(\alpha)}y_{h\alpha'}.
    \]
    In particular, we have $Y(\sigma(p))=y_p$ for every $p\in[q]^m$.
  \end{fact}
  \begin{proof}[Proof of \cref{fact:Y-sys}]
    We have $Y=G^{\otimes m}y$ and
    $\src(\sigma(h)\alpha)=\{h\}\times\src(\alpha)$, since the support
    at a systematic position $\sigma(i)$ is $\{i\}$. The second
    statement is the case $j=m$.
  \end{proof}

  Now we show each part:
  \begin{itemize}
  \item[(a)] Let $\alpha,\beta\in[L]^{m-j}$. By \cref{fact:Y-sys} and
    the bilinearity of $\Phi$, we have
    \[
      R_j(\alpha,\beta)
      =\sum_{h\in[q]^j}\ \sum_{\alpha'\in\src(\alpha)}\ \sum_{\beta'\in\src(\beta)}\Phi(y_{h\alpha'},y_{h\beta'})
      =\sum_{\alpha'\in\src(\alpha)}\ \sum_{\beta'\in\src(\beta)}Z_j(\alpha',\beta').
    \]
    Since $\src(\alpha,\beta)=\src(\alpha)\times\src(\beta)$, the
    right-hand side is $(G^{\otimes2(m-j)}Z_j)(\alpha,\beta)$.
  \item[(b)] We split $h\in[q]^j$ as $h=(h',\ell)$ with
    $h'\in[q]^{j-1}$ and $\ell\in[q]$, so that
    $\sigma(h)\alpha=\sigma(h')\sigma(\ell)\alpha$. Then
    \[
      R_j(\alpha,\beta)
      =\sum_{\ell\in[q]}\ \sum_{h'\in[q]^{j-1}}\Phi\big(Y(\sigma(h')\sigma(\ell)\alpha),\,Y(\sigma(h')\sigma(\ell)\beta)\big)
      =\sum_{\ell\in[q]}R_{j-1}\big(\sigma(\ell)\alpha,\,\sigma(\ell)\beta\big).
    \]
  \item[(c)] By the definition of $R_m$ and \cref{fact:Y-sys}, we
    have
    \[
      R_m
      =\sum_{p\in[q]^m}\Phi\big(Y(\sigma(p)),Y(\sigma(p))\big)
      =\sum_{p\in[q]^m}\Phi(y_p,y_p).
    \]
  \end{itemize}
\end{proof}

So if \eqref{eq:master} has an integer solution,
then the honest tables are tensor codewords that satisfy the trace
identities, and $R_m=0$. Now we give a test, which we call the
\emph{trace test}, that checks these three properties of given tables
$W,R_1,\dots,R_{m-1}$ by querying only a few of their entries: it
runs the line test on each table and checks each trace identity and
the final sum at a random point.

\begin{definition}[Trace test, one round]\label{def:test}
  Suppose that we have oracle access to $U$ and to tables
  $W:[L]^m\to\Z^d$ and $R_j:[L]^{m-j}\times[L]^{m-j}\to\Z$ for
  $1\le j\le m-1$. Let $Y:=(W,U)$, and let
  $R_0(\alpha,\beta):=\Phi(Y(\alpha),Y(\beta))$ for
  $\alpha,\beta\in[L]^m$ (the table $R_0$ is not given, so we compute
  its entries from $W$ and $U$ when we need them). One round of the
  trace test picks a uniformly random pair
  $(a,b)\in[L]^m\times[L]^m$ and accepts if all of the following
  checks pass, where $a_{>j}=(a_{j+1},\dots,a_m)$ and similarly for
  $b$:
  \begin{enumerate}[nosep]
  \item (Line tests.) Run the line test of \cref{def:line-test} on
    $W$ at the point $a$, and on $R_j$ at the point $(a_{>j},b_{>j})$
    for each $1\le j\le m-1$ (that is, check that every line of the
    table through this point is a codeword of $G$).
  \item (Trace checks.) For each $1\le j\le m-1$,
    check~\eqref{eq:trace} at the point $(a_{>j},b_{>j})$, that is,
    check that
    \[
      R_j(a_{>j},b_{>j})=\sum_{\ell\in[q]}R_{j-1}\big(\sigma(\ell)a_{>j},\,\sigma(\ell)b_{>j}\big).
    \]
  \item (Final check.) Check~\eqref{eq:trace} for $j=m$ with $0$ in
    place of $R_m$, that is, check that
    \[
      \sum_{\ell\in[q]}R_{m-1}(\sigma(\ell),\sigma(\ell))=0.
    \]
  \end{enumerate}
\end{definition}
Now we analyze the costs of the trace test. We use the following fact
(here and later) to bound quantities that depend on $q$ and $m$.

\begin{fact}\label{fact:small}
  We have that $\poly(q,m)\cdot\polylog(q)^{O(m)}$ is $K^{o(1)}$. In particular, $L^m=K^{1+o(1)}$, $\delta^{-m}=K^{o(1)}$, $(L/q)^{O(m)}=K^{o(1)}$, and $\kappa_{2m}=K^{o(1)}$.
\end{fact}
\begin{proof}
  We have $q=\Theta(\log K)$ and
  $m=\log K/\log q=O(\log K/\log\log K)$. The logarithm of
  $\polylog(q)^{O(m)}$ is
  $O(m\log\log q)=O(\log K\cdot\log\log\log K/\log\log K)=o(\log K)$,
  and $\log\poly(q,m)=O(\log\log K)$.
\end{proof}

\begin{proposition}\label{prop:trace-cost}
  In one round of the trace test, we query $O(m^2L)$ entries of $W$
  and of the $R_j$'s, perform $O(m^2)$ line checks and $O(mq)$
  evaluations of $\Phi$, and read $O(mq)$ entries of $U$. All of these
  quantities are $K^{o(1)}$.
\end{proposition}
\begin{proof}
  The line tests check $m$ lines of $W$ and $2(m-j)$ lines of $R_j$
  for each $1\le j\le m-1$, which is $O(m^2)$ lines with $L$ entries
  each. The trace check for $R_j$ reads one entry of $R_j$ and $q$
  entries of $R_{j-1}$, where for $j=1$ each of the $q$ entries of
  $R_0$ takes one evaluation of $\Phi$, two entries of $W$ and two
  entries of $U$. The final check reads $q$ entries of $R_{m-1}$.
  Since $q\le L$, this gives the counts. Since
  $L\le q\,\polylog(q)$, all of the counts are $\poly(q,m)$, which is
  $K^{o(1)}$ by \cref{fact:small}.
\end{proof}

Now we show that the trace test is complete and sound: the honest
tables always pass, and if \eqref{eq:master} has no integer solution,
then a round rejects \emph{every} choice of tables with probability at
least $K^{-o(1)}$ (we amplify this probability afterwards).

\begin{lemma}[Completeness and soundness of the trace test]\label{lem:trace}
  Let $U=G^{\otimes m}u$ be the encoding of the labels, and let
  $\lambda:=\delta^{2m}/(4L^{2}\kappa_{2m})$. We have the following:
  \begin{enumerate}[nosep,label=(\alph*)]
  \item If~\eqref{eq:master} has an integer solution $v$, then the honest tables constructed from $v$ pass a round of the trace test with probability $1$.
  \item If~\eqref{eq:master} has no integer solution, then for every choice of the tables $W,R_1,\dots,R_{m-1}$, a round of the trace test rejects with probability at least $\lambda$.
  \end{enumerate}
\end{lemma}
Note that $1/\lambda=K^{o(1)}$ by \cref{fact:small}.

\begin{proof}
We show the parts:
\begin{enumerate}[label=(\alph*)]
  
\item By Lemma~\ref{lem:honest}(a) and Lemma~\ref{lem:tensor}(a) every
  line test passes, by Lemma~\ref{lem:honest}(b) every trace check
  passes, and by Lemma~\ref{lem:honest}(b,c) the final sum is
  $R_m=\sum_p\Phi(y_p,y_p)=0$.

\item Fix tables $W, R_1, \ldots, R_{m-1}$, let $\eta$ be the
  probability that a round rejects, and let $\kappa:=\kappa_{2m}$ and
  $\zeta:=\kappa\eta$. Suppose for contradiction that
  $\eta<\lambda$.

  The high-level idea is as follows. Since a round rejects with
  probability less than $\lambda$, so does each line test, which means
  every table is close to (though not necessarily equal to) a tensor
  codeword. Since $W$ is integer-valued, the codeword close to $W$
  encodes integer vectors $\hat v$ (this is the integrality property
  of the tensor code, \cref{lem:tensor}(e)). Since $\hat v$ does not
  satisfy~\eqref{eq:master}, the honest $R_m$ for $\hat v$ is
  nonzero, but the final check requires this value to be $0$. We use this to find one check that
  fails with probability at least $\lambda$, which is a contradiction.

  \emph{Nearby codewords.} We first show that every table is close to
  a tensor codeword. Let $R$ be one of the tables
  $W,R_1,\dots,R_{m-1}$, and let $r\le 2m$ be its number of axes. In a
  round, we run the line test on $R$ at a uniformly random point of
  $[L]^r$, and it rejects with probability at most $\eta$. So by
  \cref{lem:robust}, we have
  \[
    \dist(R,G^{\otimes r})\le\kappa_r\,\eta\le\kappa\eta=\zeta.
  \]
  Let $R'$ be a tensor codeword (over $\Q^d$ for $W$, and over
  $\Q$ for $R_j$) nearest to $R$, so that
  $\dist(R,R')\le\zeta$. Since $\eta<\lambda$, we have
  $\zeta=\kappa\eta<\kappa\lambda=\delta^{2m}/(4L^2)<\delta^m$. So
  $W$ is an integral word with
  $\dist(W,W')<\delta^m$, so by Lemma~\ref{lem:tensor}(e), the
  source $\hat v$ of $W'$ is integral, that is,
  $\hat v_p\in\Z^d$ for every $p\in[q]^m$.

  \emph{The honest tables for $\hat v$.} Let $\widehat R_0,\dots,\widehat R_m$ be
  the tables of \cref{def:honest} constructed from $\hat v$ in place
  of $v$, and let $\hat y_p:=(\hat v_p,u_p)$. By \cref{lem:honest},
  each of $\widehat R_0,\dots,\widehat R_{m-1}$ is a tensor codeword, these tables
  satisfy the trace identity~\eqref{eq:trace} for every
  $1\le j\le m$, and
  \[
    \widehat R_m=\sum_{p\in[q]^m}\Phi(\hat y_p,\hat y_p)\ne0,
  \]
  where the inequality holds because $\hat v$ is integral
  and~\eqref{eq:master} has no integer solution. Recall that $R_0$
  is computed from $W$ and $U$. If we replace $W$ by $W'$ in
  this computation, we get exactly $\widehat R_0$, so we let
  $R'_0:=\widehat R_0$. We consider
  two cases.

  \emph{Case 1: $R'_j\ne \widehat R_j$ for some $1\le j\le m-1$.} Let
  $j$ be the smallest such index, so that
  $R'_{j-1}=\widehat R_{j-1}$, and let $D:=R'_j-\widehat R_j$. Then
  $D$ is a nonzero tensor codeword on $2(m-j)$ axes, so by
  Lemma~\ref{lem:tensor}(d) it is nonzero at a fraction at least
  $\delta^{2(m-j)}\ge\delta^{2m}$ of the points of $[L]^{2(m-j)}$. By
  the trace identity for $\widehat R_j$ and $\widehat R_{j-1}=R'_{j-1}$, we
  have
  \begin{equation}\label{eq:D}
    D(\alpha,\beta)=R'_j(\alpha,\beta)-\sum_{\ell\in[q]}R'_{j-1}\big(\sigma(\ell)\alpha,\sigma(\ell)\beta\big).
  \end{equation}

  Consider the trace check for $R_j$ in a round with the pair
  $(a,b)$. It reads $R_j$ at the point $(a_{>j},b_{>j})$ and, for each
  $\ell\in[q]$, it reads $R_{j-1}$ at the point
  $(\sigma(\ell)a_{>j},\sigma(\ell)b_{>j})$, where for $j=1$ we
  compute the latter value from $U$ and from $W$ at the points
  $\sigma(\ell)a_{>1}$ and $\sigma(\ell)b_{>1}$. Call the pair $(a,b)$
  \emph{bad} if one of the tables that the check reads ($R_j$, and
  $R_{j-1}$ or $W$) differs from its nearby codeword at one of these
  points, and \emph{good} otherwise. When $(a,b)$ is good, by
  \eqref{eq:D} the difference of the two sides of the trace check
  equals $D(a_{>j},b_{>j})$, so the round rejects whenever this value
  is nonzero. Since $(a_{>j},b_{>j})$ is uniformly distributed over
  $[L]^{2(m-j)}$, we obtain
  \begin{equation}\label{eq:good-pair}
    \eta \ge \delta^{2m}-\Pr[(a,b)\text{ is bad}].
  \end{equation}
  Now we bound the probability that $(a,b)$ is bad:
  \begin{itemize}[nosep]
  \item The table $R_j$ differs from $R'_j$ at the uniformly
    random point $(a_{>j},b_{>j})$ with probability at most $\zeta$.
  \item Suppose $j\ge2$. The point
    $(\sigma(\ell)a_{>j},\sigma(\ell)b_{>j})$ determines
    $(a_{>j},b_{>j})$, so each of the at most $\zeta L^{2(m-j+1)}$
    points where $R_{j-1}$ differs from $R'_{j-1}$ is read for
    at most one of the $L^{2(m-j)}$ values of $(a_{>j},b_{>j})$. So
    the check reads such a point with probability at most $\zeta L^2$.
  \item Suppose $j=1$. In the same way, each of the at most
    $\zeta L^m$ points where $W$ differs from $W'$ is read for
    at most one of the $L^{m-1}$ values of $a_{>1}$. So $W$ differs
    from $W'$ at some point $\sigma(\ell)a_{>1}$ with
    probability at most $\zeta L$, and the same holds for $b_{>1}$.
  \end{itemize}
  In both cases, $(a,b)$ is bad with probability at most
  \[
    \zeta+2\zeta L^2\le 3L^2\zeta=3L^2\kappa\eta<3L^2\kappa\lambda=\tfrac34\,\delta^{2m},
  \]
  where the strict inequality uses $\eta<\lambda$. By
  \eqref{eq:good-pair}, we have
  $\eta\ge\delta^{2m}-\tfrac34\,\delta^{2m}=\tfrac14\,\delta^{2m}\ge\lambda$,
  where the last inequality uses $\kappa\ge 1$ and $L\ge1$.

  \emph{Case 2: $R'_j=\widehat R_j$ for every $1\le j\le m-1$.} By
  the trace identity for $\widehat R_m$ and $\widehat R_{m-1}=R'_{m-1}$, we
  have
  \[
    \sum_{\ell\in[q]}R'_{m-1}(\sigma(\ell),\sigma(\ell))=\widehat R_m\ne0.
  \]
  If $\sum_\ell R_{m-1}(\sigma(\ell),\sigma(\ell))$ is nonzero, then
  the final check fails in every round, so $\eta=1\ge\lambda$. Otherwise, the
  two sums differ, so $R_{m-1}\ne R'_{m-1}$. Since
  $R'_{m-1}$ is a tensor codeword nearest to $R_{m-1}$, this
  means that $R_{m-1}$ is not a tensor codeword. By
  Lemma~\ref{lem:tensor}(b), some line of $R_{m-1}$ (a row or a
  column) is not a codeword of $G$. Suppose that it is the row
  $\ell_0$ (the case of a column is the same). The line test on
  $R_{m-1}$ at the point $(a_m,b_m)$ checks the row $a_m$, and
  $a_m=\ell_0$ with probability $1/L$. So we have
  $\eta\ge1/L\ge\lambda$.

  In both cases we get $\eta\ge\lambda$, which contradicts our
  assumption that $\eta<\lambda$.
\end{enumerate}
\end{proof}

\paragraph{Amplifying the trace test.}
When \eqref{eq:master} has no integer solution, \Cref{lem:trace}
guarantees that one round of the trace test rejects with probability
at least $\lambda=K^{-o(1)}$. Now we show how to amplify this
probability to $2/3$ without increasing the number of random bits
used.

Since $L$ is a power of two, we can identify a pair
$(a,b)\in[L]^m\times[L]^m$ with a string $z\in\{0,1\}^\mu$, where
$\mu:=2m\log_2L$. We call the round of the trace test with the pair
given by $z$ the \emph{round on $z$}. Let
$a_1,\dots,a_M\in\{0,1\}^\mu$ be the strings of \Cref{lem:amplify} for
$\mu$ and $\lambda$. The
\emph{amplified trace test} samples a uniformly random
$z\in\{0,1\}^\mu$, runs the round on $z\oplus a_i$ for every
$i\in[M]$, and accepts if all of these rounds accept.

\begin{corollary}\label{cor:amplified}
  The amplified trace test uses $\mu=(2+o(1))\log_2K$ random bits and
  runs $M=K^{o(1)}$ rounds. If~\eqref{eq:master} has an integer
  solution $v$, then it accepts the honest tables constructed from $v$
  with probability $1$. If~\eqref{eq:master} has no integer solution,
  then for every choice of tables, it rejects with probability at
  least $2/3$.
\end{corollary}
\begin{proof}
  Since $q^m=K$, we have
  $\mu=2m\log_2q+2m\log_2(L/q)=2\log_2K+o(\log K)$ by
  \cref{fact:small}, and $M=O(\mu^2/\lambda)=K^{o(1)}$.
  If~\eqref{eq:master} has an integer solution $v$, then every
  round accepts the honest tables by \cref{lem:trace}(a). If it has
  no integer solution, then the round on a uniformly random $z$
  rejects with probability at least $\lambda$ by
  \cref{lem:trace}(b). So by \Cref{lem:amplify}, applied to the set of
  strings $z$ for which the round on $z$ rejects, the amplified trace
  test rejects with probability at least $2/3$.
\end{proof}

\subsection{The Protocol}\label{sec:access}

In this section, we give the protocol.

\paragraph{Notation.} Recall that we identify $[K]$ with $[q]^m$. For
a chunk $p\in[q]^m$, we write $c_{p-1}$ and $c_p$ for the
configurations at the start and at the end of chunk $p$. For $r\ge1$,
we call a point $\alpha\in[L]^r$ with $\key(\alpha)=\alpha$ a
\emph{key} of $[L]^r$.  Since $\src(\alpha)$ depends only on
$\key(\alpha)$, a tensor codeword takes the same value at $\alpha$ and
at $\key(\alpha)$, so Merlin only needs to supply one entry per key.

In the previous section, we gave a test for checking that
\eqref{eq:master} holds using $K^{o(1)}$ queries to the tables. In the
protocol, we never construct the tables explicitly; instead we have
Merlin supply ``expensive'' entries in his message and Arthur compute
any other entries that he needs by himself. Let $A$, $C$ and $D$ be
three positive integer thresholds that we use to determine which
entries are expensive (we set their values later in
\Cref{sec:complexities}).

\paragraph{The protocol.} The protocol goes as follows:

\begin{enumerate}

\item Merlin sends the following:

  \begin{itemize}

  \item the configurations $c_0,\dots,c_K$,

  \item $W(\alpha)$ for every key $\alpha$ of $[L]^m$ with
    $|\src(\alpha)|>C$, and

  \item for each $1\le j\le m-1$ with $q^j>A$, $R_j(\alpha,\beta)$
    for every pair of keys $\alpha,\beta$ of $[L]^{m-j}$ with
    $q^j|\src(\alpha)||\src(\beta)|>D$.

  \end{itemize}

\item Arthur checks the following:

  \begin{itemize}

  \item Merlin's message has the format above, and every integer in
    it has absolute value at most $T^{12}$,

  \item $c_0$ is the start configuration of $\mathcal{M}$ on $x$ and
    $c_K$ is the accepting configuration, and

  \item the amplified trace test accepts, where Arthur computes the
    table $U$ himself and answers queries to the tables
    $W,R_1,\dots,R_{m-1}$ as described below,

  \end{itemize}

  and accepts if and only if all checks pass.

\end{enumerate}

We describe how Merlin computes his message in
\Cref{sec:complexities}. Arthur answers queries to the tables as
follows:

\emph{Queries to $W$.} For a query $\alpha\in[L]^m$, if
$|\src(\alpha)|\le C$, then for each $p\in\src(\alpha)$, Arthur
computes the chunk vector $v_p$ by simulating $\mathcal{M}$ for $B$
steps starting from the configuration $c_{p-1}$, and he returns
$\sum_{p\in\src(\alpha)}v_p$. Otherwise, he returns the entry
$W(\key(\alpha))$ of Merlin's message.

\emph{Queries to $R_j$ for $1\le j\le m-1$.} For a query
$(\alpha,\beta)\in[L]^{m-j}\times[L]^{m-j}$, let
\[
  \theta:=q^j|\src(\alpha)||\src(\beta)|.
\]
\begin{enumerate}[nosep,label=(\roman*)]
\item\label{case:direct} If $\theta\le D$, then Arthur computes the chunk vectors
  $v_{h\alpha'}$ and $v_{h\beta'}$ for all $h\in[q]^j$,
  $\alpha'\in\src(\alpha)$ and $\beta'\in\src(\beta)$ by simulating
  these chunks as above, and he returns
  \[
    \sum_{h\in[q]^j}\ \sum_{\alpha'\in\src(\alpha)}\ \sum_{\beta'\in\src(\beta)}\Phi(y_{h\alpha'},y_{h\beta'}).
  \]
\item\label{case:indirect} Otherwise, if $q^j\le A$, then Arthur computes
  $Y(\sigma(h)\alpha)$ and $Y(\sigma(h)\beta)$ for each $h\in[q]^j$,
  using queries to $W$ (answered as above) and entries of $U$, and he
  returns
  $\sum_{h\in[q]^j}\Phi(Y(\sigma(h)\alpha),Y(\sigma(h)\beta))$.
\item\label{case:merlin} Otherwise, he returns the entry $R_j(\key(\alpha),\key(\beta))$
  of Merlin's message.
\end{enumerate}

Now we show completeness and soundness. We make use of the following
lemma, which says that every integer in the honest message can be
represented using $O(\log T)$ bits (the exponent $12$ is not
important).

\begin{lemma}\label{lem:bits}
  For $T\ge T_0$, every integer in the honest message has absolute
  value at most $T^{12}$.
\end{lemma}
\begin{proof}
  The honest message consists of the bits of the configurations,
  entries of $W$, and entries of $R_1,\dots,R_{m-1}$, so it suffices
  to bound the entries of the honest tables. Let
  $\alpha,\beta\in[L]^m$. We bound the following, using
  $d+2S+1\le T^2$, $4H+2\le T$ and $F\le T^2$, which hold for
  $T\ge T_0$.
  \begin{itemize}[nosep]
  \item \emph{Entries of $Y(\alpha)$.} Chunk vectors and labels are
    binary vectors, and $Y(\alpha)$ is the sum of
    $|\src(\alpha)|\le K\le T$ of the vectors $y_p$. So every entry
    of $Y(\alpha)$ and in particular of $W(\alpha)$ is at most $T$.
  \item \emph{Linear forms.} Each linear form $\ell_i$ or $\ell'_i$
    in Lemma~\ref{lem:chunk}(c) has at most $d+2S+1$ variables and
    coefficients of absolute value at most $2(2H+1)$. So
    $|\ell_i(Y(\alpha))|$ and $|\ell'_i(Y(\alpha))|$ are at most
    $T^2\cdot T\cdot T=T^4$.
  \item \emph{Values of $\Phi$.} The value $\Phi(Y(\alpha),Y(\beta))$
    is a sum of $F$ products of two values as above. So
    $|\Phi(Y(\alpha),Y(\beta))|\le T^2\cdot(T^4)^2=T^{10}$.
  \item \emph{Entries of $R_j$.} An entry of $R_j$ is a sum of
    $q^j\le K\le T$ values of $\Phi$ as above. So it has absolute
    value at most $T^{11}$.
  \end{itemize}
\end{proof}  

\paragraph{Completeness.} Suppose $\mathcal{M}$ accepts $x$ and Merlin
is honest, that is, he sends the true configurations and the entries
of the honest tables constructed from the true chunk vectors $v$.
Then Arthur's first check passes by \cref{lem:bits}, his second check
passes, and $v$ is an integer solution to~\eqref{eq:master} by
\cref{cor:master}. Arthur answers every table query correctly. So the
amplified trace test accepts by \cref{cor:amplified}.

\paragraph{Soundness.} Suppose $\mathcal{M}$ rejects $x$, and fix any message
that passes Arthur's first two checks. The message determines the
labels $u_p=(1,c_{p-1},c_p)$, and hence their encoding $U$. Since
Arthur's procedure for answering table queries is deterministic, the
message also determines fixed tables $W,R_1,\ldots,R_{m-1}$, whose
entries are the answers Arthur would give to all possible queries.
So Arthur runs the amplified trace test on these fixed tables.

Since the message passes Arthur's second check, $c_0$ is the start
configuration and $c_K$ is the accepting configuration. So by
\cref{cor:master}, \eqref{eq:master} has no integer solution, since
otherwise $\mathcal{M}$ would accept $x$. Then by
\cref{cor:amplified}, the amplified trace test rejects these tables
with probability at least $2/3$, and we get that Arthur accepts with
probability at most $1/3$.

\subsection{Complexities}\label{sec:complexities}

We analyze the complexities of the protocol.

Recall that in \Cref{sec:setup} we set the parameters $K=\tau/S$ and
$B=TS/\tau$, where
\[
  \tau=\max\Bigl\{N,\;T^{3/4}N^{1/8}S^{1/2},\;\min\bigl\{T^{1/3}N^{2/3}S^{1/6},\,T^{2/3}N^{1/4}S^{1/3}\bigr\}\Bigr\}<T.
\]
We now set the thresholds from \Cref{sec:access}:
\[
  A := \frac{T}{\tau},\qquad
  C := \frac{\tau^3}{T^2S^2},\qquad
  D := AC=\frac{\tau^2}{TS^2}.
\]
We round $A$ and $C$ up to integers and then set $D=AC$, and we assume
from now on that $A$, $C$ and $D$ are integers. We choose these
thresholds so that each of the main costs of the protocol is at most
$\tau$ (see Table~\ref{tab:identities}).

\begin{lemma}\label{lem:identities}
  We have
  \begin{equation}\label{eq:identities}
  \begin{gathered}
    KS=\tau,\qquad DBS=\tau,\qquad \frac{K^2}{AD}=\tau,\\
    \frac{BHK}{C}\le \tau,\qquad ABH\le \tau,\qquad N\le \tau.
  \end{gathered}
  \end{equation}
\end{lemma}
\begin{proof}
  The three identities and the inequality $N\le\tau$ follow from the
  definitions. For $BHK/C\le\tau$, we have $BHK/C=T^3HS^2/\tau^3$,
  which is at most $\tau$ if and only if $\tau^4\ge T^3N^{1/2}S^2$, and
  this holds by the second term in the definition of $\tau$. For
  $ABH\le\tau$, we have $ABH=T^2SN^{1/2}/\tau^2$, which is at most
  $\tau$ if and only if $\tau^3\ge T^2SN^{1/2}$. By the second term in
  the definition of $\tau$, we have
  $\tau^3\ge T^{9/4}N^{3/8}S^{3/2}$, which is at least $T^2SN^{1/2}$
  since $N\le T$.
\end{proof}

\begin{table}[ht]
\centering
\renewcommand{\arraystretch}{1.25}
\begin{tabular}{@{}lp{0.52\textwidth}l@{}}
  \hline
  Bound & What it bounds & Used for \\
  \hline
  $KS=\tau$ & bits for the configurations $c_0,\dots,c_K$ & message length \\
  $BHK/C\le\tau$ & bits for the entries of $W$ that Merlin sends & message length \\
  $K^2/(AD)=\tau$ & number of entries of the $R_j$'s that Merlin sends & message length \\
  $DBS=\tau$ & Arthur answering a query to $R_j$ in case~\ref{case:direct} & Arthur's time \\
  $ACBS=DBS=\tau$ & Arthur's queries to $W$ in case~\ref{case:indirect} & Arthur's time \\
  $ABH\le\tau$ & the rest of Arthur's work in case~\ref{case:indirect} & Arthur's time \\
  $N\le\tau$ & Arthur reading the input & Arthur's time \\
  \hline
\end{tabular}
\caption{What each bound in \cref{lem:identities} is used for (all
  costs are up to $T^{o(1)}$ factors).}
\label{tab:identities}
\end{table}

Arthur and Merlin both use fast matrix multiplication. We say that a
matrix product has \emph{shape} $\langle r,k,c\rangle$ if it
multiplies matrices of dimensions $r\times k$ and $k\times c$; we call
$k$ its \emph{inner dimension} and $r$ and $c$ its \emph{outer
dimensions}.

\begin{lemma}[Fast matrix multiplication \cite{OAI26,Pas26,Uzn26,ABZ26}]\label{lem:rect-mm}
  For every $\eps>0$ and every integer $h\ge1$, there are algorithms
  that compute products of integer matrices of the following shapes
  using the following numbers of arithmetic operations:
  \begin{enumerate}[nosep,label=(\alph*)]
  \item shape $\langle h,h,h\rangle$, using $O(h^{9/4+\eps})$
    operations;
  \item shapes $\langle h^2,h^2,h\rangle$ and
    $\langle h,h^2,h^2\rangle$, using $O(h^{4+\eps})$ operations;
  \item shape $\langle h,h^3,h\rangle$, using $O(h^{49/12+\eps})$
    operations.
  \end{enumerate}
  These algorithms also apply to matrices whose entries are
  themselves matrices (\emph{blocks}) of compatible dimensions.
\end{lemma}
We defer the proof to Appendix~\ref{app:mm}.

\paragraph{Merlin's message length.} We show that the honest message has length at most $\tau\cdot T^{o(1)}$ bits.
We use the following counting lemma:

\begin{lemma}[Counting large products]\label{lem:count}
  Let $s_1,\dots,s_L\ge0$ with $\sum_\ell s_\ell\le\Lambda$, let $r\ge1$ and $\theta>0$. At most $\Lambda^r/\theta$ tuples $(\ell_1,\dots,\ell_r)\in[L]^r$ have $\prod_is_{\ell_i}>\theta$.
\end{lemma}
\begin{proof}
  We have
  $\sum_{(\ell_1,\dots,\ell_r)}\prod_is_{\ell_i}=(\sum_\ell s_\ell)^r\le\Lambda^r$,
  and each tuple with product more than $\theta$ contributes more than
  $\theta$ to this sum.
\end{proof}

\emph{Entries of $W$.} Merlin sends $W(\alpha)$ for the keys $\alpha$
of $[L]^m$ with $|\src(\alpha)|>C$. Recall that keys correspond to
tuples of distinct supports. By \cref{lem:code}(a), the sum of the
sizes of the distinct supports is at most $L$. Applying
\cref{lem:count} with $r=m$ and $\theta=C$, we obtain that there are
at most $L^m/C$ such keys.

\emph{Entries of $R_j$.} For each $1\le j\le m-1$ with $q^j>A$, Merlin
sends $R_j(\alpha,\beta)$ for the pairs of keys $\alpha,\beta$ of
$[L]^{m-j}$ with $q^j|\src(\alpha)||\src(\beta)|>D$. By
\cref{lem:count} with $r=2(m-j)$ and $\theta=D/q^j$, the number of such
pairs is at most
\[
  \frac{L^{2(m-j)}q^j}{D}\;\le\;\frac{L^{2m}}{Dq^j},
\]
where the inequality uses $L\ge q$. Summing over all $j$ with $q^j>A$,
the number of entries of the $R_j$'s that Merlin sends is at most
\[
  \frac{L^{2m}}{D}\sum_{j\,:\,q^j>A}q^{-j}\;\le\;\frac{2L^{2m}}{AD}.
\]

Now we add up the lengths. Each entry of $W$ contains $d$ integers,
each entry of $R_j$ is a single integer, and the configurations
$c_0,\dots,c_K$ take $O(KS)$ bits. By \cref{lem:bits}, every integer in
the honest message has $O(\log T)$ bits. So the honest message has at
most
\[
  \Big(KS+\frac{L^m}{C}\cdot d+\frac{2L^{2m}}{AD}\Big)\cdot O(\log T)
\]
bits. We have $L^m=K^{1+o(1)}$ by \cref{fact:small}, and
$d=\widetilde O(BH)$ since $d=B(g+3H)$, $g=\widetilde O(S)$ and
$S\le H$. So the length of the honest message is at most
\[
  \Big(KS+\frac{BHK}{C}+\frac{K^2}{AD}\Big)\cdot T^{o(1)}
  \;\le\;\tau\cdot T^{o(1)},
\]
where the inequality holds by \eqref{eq:identities}.

\paragraph{Arthur's running time.} We show that Arthur runs in time $\tau\cdot T^{o(1)}$.
Arthur multiplies a square matrix by a rectangular one. Write
$\mathrm{MM}(H,R)$ for the number of arithmetic operations needed to
compute a product of shape $\langle H,H,R\rangle$ of matrices with
$O(\log T)$-bit integer entries. We use the following corollary of
\cref{lem:rect-mm}.

\begin{corollary}[Products of a square matrix and a rectangular matrix]\label{lem:rect}
  For every $\varepsilon>0$ and all integers $H,R\ge1$, we have the
  following, where $N=H^2$:
  \begin{enumerate}[nosep,label=(\alph*)]
  \item $\mathrm{MM}(H,R)\le O\big(H^2R^{\,1/4+\varepsilon}\big)$ if
    $R\le H$, and
    $\mathrm{MM}(H,R)\le O\big(R\,H^{\,5/4+\varepsilon}\big)$ if
    $R\ge H$.
  \item $\mathrm{MM}(H,R)\le O\big(N^{1+\varepsilon}\cdot\max\{1,\,R/N^{1/4}\}\big)$.
  \end{enumerate}
\end{corollary}
\begin{proof}
  In both parts we pad the matrices with zeros and split them into
  blocks.
  \begin{itemize}
  \item[(a)] We use square blocks of side $h:=\min\{H,R\}$ and
    \cref{lem:rect-mm}(a). If $R\le H$, then the product consists of
    $\lceil H/R\rceil^2\le4H^2/R^2$ products of $R\times R$ blocks,
    which cost $O(H^2R^{1/4+\varepsilon})$ operations in total. If
    $R\ge H$, then it consists of $\lceil R/H\rceil\le2R/H$ products
    of $H\times H$ blocks, which cost $O(RH^{5/4+\varepsilon})$
    operations in total.
  \item[(b)] Let $h:=\lceil H^{1/2}\rceil$. We pad the $H\times H$
    matrix to an $h^2\times h^2$ matrix, and we split the columns of
    the $H\times R$ matrix into
    $\lceil R/h\rceil\le2\max\{1,R/N^{1/4}\}$ groups of at most $h$
    columns. So the product consists of at most
    $2\max\{1,R/N^{1/4}\}$ products of shape
    $\langle h^2,h^2,h\rangle$, each of which costs
    $O(h^{4+\varepsilon})=O(N^{1+\varepsilon})$ operations by
    \cref{lem:rect-mm}(b).
  \end{itemize}
\end{proof}

For Arthur's product, the width of the rectangular matrix is $AB$, and
our choice of $\tau$ makes this product affordable.

\begin{lemma}\label{lem:mm-tau}
  For every $\eps>0$, we have $\mathrm{MM}(H,AB)\le O(\tau\cdot T^{\eps})$.
\end{lemma}
\begin{proof}
  Recall that $H^2=N$ and $AB=T^2S/\tau^2\le T^2$. We apply
  \cref{lem:rect} with $\eps/2$ in place of $\varepsilon$, and we use
  $N\le T$ and $AB\le T^2$ to bound the factors $N^{\eps/2}$ and
  $(AB)^{\eps/2}$ by $T^{\eps}$. By the definition of $\tau$, at least
  one of the following two cases holds.

  \emph{Case 1: $\tau\ge T^{1/3}N^{2/3}S^{1/6}$.} We apply
  \cref{lem:rect}(a). If $AB\le H$, then
  $\mathrm{MM}(H,AB)=O(N(AB)^{1/4})\cdot T^{\eps}$, and
  $N(AB)^{1/4}=NT^{1/2}S^{1/4}/\tau^{1/2}\le\tau$ by the assumption of
  this case. If $AB\ge H$, then
  $\mathrm{MM}(H,AB)=O(ABN^{5/8})\cdot T^{\eps}$, and
  $ABN^{5/8}=T^2SN^{5/8}/\tau^2\le\tau$, since the second term in the
  definition of $\tau$ gives
  $\tau^3\ge T^{9/4}N^{3/8}S^{3/2}\ge T^2SN^{5/8}$ (using $N\le T$).

  \emph{Case 2: $\tau\ge T^{2/3}N^{1/4}S^{1/3}$.} We apply
  \cref{lem:rect}(b), which gives
  $\mathrm{MM}(H,AB)=O(N+N^{3/4}AB)\cdot T^{\eps}$. We have
  $N\le\tau$, and $N^{3/4}AB=N^{3/4}T^2S/\tau^2\le\tau$ by the
  assumption of this case.
\end{proof}

Arthur evaluates many values of $\Phi$ at once, using one matrix
product with $X$.

\begin{lemma}[Evaluating $\Phi$ in batches]\label{lem:batch}
  Given $P$ pairs of vectors $(y_i,y'_i)$ in $\Z^{d+2S+1}$ with
  $O(\log T)$-bit entries, we can compute $\Phi(y_i,y'_i)$ for all
  $i\in[P]$ in time $O(PBH)\cdot\polylog(T)+\mathrm{MM}(H,PB)$.
\end{lemma}
\begin{proof}
  By \cref{lem:chunk}(c,d), each value $\Phi(y,y')$ is a sum of
  products of linear forms in $y$ and $y'$, and we can evaluate all of
  these linear forms in $O(d)$ time per pair, except for the forms
  $(J_Xc^k)_{(a,o)}$, where $c^k\in\Z^H$ is the part of $y'$ that
  corresponds to the column-indicator vector for step $k$. These
  satisfy $(J_Xc^k)_{(a,0)}=(Xc^k)_a$ and
  $(J_Xc^k)_{(a,1)}=\sum_b c^k_b-(Xc^k)_a$, so it suffices to compute
  $Xc^k$ for the $PB$ vectors $c^k$ that appear in the $P$ pairs. We
  place these vectors into an $H\times PB$ matrix and multiply it by
  the $H\times H$ matrix $X$, which takes $\mathrm{MM}(H,PB)$ time.
  The column sums and all remaining operations take
  $O(PBH)\cdot\polylog(T)$ time, since $d=\widetilde O(BH)$. All
  integers involved have $O(\log T)$ bits, since we only add
  $\poly(T)$ of the entries and multiply pairs of such sums, as in the
  proof of \cref{lem:bits}.
\end{proof}

Now we bound the cost of each operation that Arthur performs in a
round of the trace test: answering a query to $W$, answering a query
to $R_j$ in each of the three cases of the protocol, and checking a
line. We use \cref{lem:batch} in case~\ref{case:indirect}, where
Arthur computes an entry of $R_j$ from entries of $W$ and $U$.

\begin{lemma}\label{lem:query}
  After the one-time costs of computing $U$ and reading $X$, Arthur
  can answer queries and check lines in the following running times,
  up to $\polylog(T)$ factors:
  \begin{itemize}[nosep]
  \item a query to $W$: $CBS+BH$;
  \item a query to $R_j$: $DBS$ in case~\ref{case:direct},
    $A(CBS+BH)+\mathrm{MM}(H,AB)$ in case~\ref{case:indirect}, and
    $1$ in case~\ref{case:merlin};
  \item checking one line of $W$: $LBH$, and checking one line of
    $R_j$: $L$, in addition to the cost of querying the entries on the
    line.
  \end{itemize}
\end{lemma}
\begin{proof}
\emph{Queries to $W$.}
If $|\src(\alpha)|\le C$, then Arthur simulates at most $C$ chunks,
each in $\widetilde O(BS)$ time. Each resulting chunk vector has
$\widetilde O(BS)$ nonzero entries, so adding them into a vector of
length $d=\widetilde O(BH)$ takes $\widetilde O(CBS+BH)$ time.
Otherwise, Arthur reads an entry of Merlin's message, which takes
$O(d)=\widetilde O(BH)$ time.

\emph{Queries to $R_j$.}
In case~\ref{case:direct}, Arthur simulates at most $2D$ chunks and
evaluates at most $D$ values of $\Phi$ on pairs of chunk vectors, each
of which takes $\widetilde O(BS)$ time by \cref{lem:chunk}(d). So this
takes $\widetilde O(DBS)$ time.

In case~\ref{case:indirect}, Arthur evaluates
$\sum_{h\in[q]^j}\Phi(Y(\sigma(h)\alpha),Y(\sigma(h)\beta))$. Write
$P=q^j\le A$. Obtaining the arguments of these $P$ values of $\Phi$
requires $2P$ queries to $W$ and $2P$ entries of $U$, which takes
$\widetilde O(A(CBS+BH))$ time. By \cref{lem:batch}, evaluating them
takes
$O(PBH)\cdot\polylog(T)+\mathrm{MM}(H,PB)\le O(ABH)\cdot\polylog(T)+\mathrm{MM}(H,AB)$
time.

In case~\ref{case:merlin}, Arthur looks up an entry of Merlin's
message.

\emph{Checking lines.}
By \cref{prop:line-cost}, checking whether a line is a codeword of $G$
takes $O(L)$ time per coordinate of its entries. So checking a line of
$W$, whose entries are vectors of length $d$, takes
$O(Ld)=\widetilde O(LBH)$ time, and checking a line of $R_j$, whose
entries are integers, takes $O(L)$ time.
\end{proof}

Finally, we add up Arthur's running time.

\emph{One-time costs.} Arthur first checks Merlin's message, which
takes time $\tau\cdot T^{o(1)}$ by the bound on its length. He computes
$U=G^{\otimes m}u$, which has $L^m$ entries that are vectors of length
$2S+1$, by applying $G$ along each of the $m$ axes. By
\cref{lem:code}(a), encoding a vector of length $q$ takes $O(L)$
additions per coordinate, so computing $U$ takes
$O(mL^mS)=K^{1+o(1)}S=\tau\cdot K^{o(1)}$ time. Reading $X$ takes
$O(N)\le O(\tau)$ time.

\emph{The cost of a round.} By \cref{prop:trace-cost}, each round
makes $O(m^2L)$ table queries, checks $O(m^2)$ lines, and evaluates
$\Phi$ at most $O(mq)$ times. We group these evaluations of $\Phi$
into batches of at most $A$ pairs and apply \cref{lem:batch} to each
batch. By \cref{lem:query,lem:batch} and \cref{fact:small}, and since
$A\ge1$ and $D=AC$, the running time of a round is at most
\[
  \big(ACBS+ABH+\mathrm{MM}(H,AB)\big)\cdot T^{o(1)} .
\]
The first two terms are at most $\tau$ by \eqref{eq:identities}, and
the third is at most $\tau\cdot T^{o(1)}$ by \cref{lem:mm-tau}.

\emph{Total.} The amplified trace test has $K^{o(1)}$ rounds by
\cref{cor:amplified}, and by \cref{lem:amplify}, computing each string $a_i$ takes
$\polylog(T)$ time after a preprocessing step that takes $K^{o(1)}$
time. So Arthur's total running
time is $\tau\cdot T^{o(1)}$.

\paragraph{Merlin's running time.} We show that for every $\eps>0$, an
honest Merlin can compute his message in time
$T^{49/48+\eps}N^{1/2}S$. More generally, we bound his running time in
terms of the cost of one kind of matrix product. Let $4\le\xi\le5$ be
a constant such that an $h\times h^3$ binary matrix can be multiplied
by an $h^3\times h$ binary matrix over the integers in time
$O(h^{\xi})$. By \cref{lem:rect-mm}(c), we can take any $\xi>49/12$
(the algorithm there is fixed for a fixed $\eps$, so on binary
matrices its arithmetic operations are on numbers with $O(\log h)$
bits). We show that for every $\eps>0$, Merlin can compute his message
in time $T^{\xi/4+\eps}N^{1/2}S$.

Merlin's main task is a matrix product whose inner dimension is much
larger than its outer dimensions. The following lemma bounds the cost
of such a product.

\begin{lemma}[Products with a large inner dimension]\label{lem:inner}
  Let $J\ge1$ and $u\ge b\ge1$, and let $r,k,c\le\poly(T)$ be positive
  integers with
  \[
    r,c\le Ju,\qquad rc\le Jub,\qquad k\ge b^2,\qquad uk\ge b^4.
  \]
  Then for every $\eps>0$, a product of shape $\langle r,k,c\rangle$
  of integer matrices with $O(\log T)$-bit entries can be computed in
  time $O\big(J\cdot uk\cdot b^{\xi-4+\eps}\big)\cdot\polylog(T)$.
\end{lemma}
We defer the proof to Appendix~\ref{app:mm}.

Throughout, let $f,f':\Z^{d+2S+1}\to\Z^F$ be the linear maps from
\cref{lem:chunk}(c), where $F=\widetilde O(BH)$, and write
$\Gamma:=L^m/K$, which is $K^{o(1)}$ by \cref{fact:small}. We have
Merlin compute his message in three steps: he simulates
$\mathcal{M}$ to obtain the configurations and the chunk vectors, he
prepares vectors whose inner products are the entries of the tables
$R_j$, and he computes the entries that he must send using matrix
products. The third step dominates the running time; this is where we
use \cref{lem:inner}.

\emph{Computing the chunk vectors.}
Merlin first simulates $\mathcal{M}$ for $T$ steps, obtaining the
configurations $c_0,\dots,c_K$ and the vectors $y_p$ for all $K$ chunks.
This takes $\widetilde O(TS)$ time.
He also computes $f(y_p)$ and $f'(y_p)$ for every chunk.
By \cref{lem:chunk}(d), this takes $O(d)$ time per chunk,
or $O(Kd)=\widetilde O(TH)$ in total.

\emph{Writing the entries of $R_j$ as inner products.}
Fix $j\in\{0,\ldots,m-1\}$, and let $P=q^j$. For each key $\alpha$ of
$[L]^{m-j}$, let $\mathbf F_\alpha\in\Z^{PF}$ be the concatenation of
the vectors $f(Y(\sigma(h)\alpha))$ over all $h\in[q]^j$, and define
$\mathbf F'_\alpha$ in the same way using $f'$. By the definitions of
$R_j$ and $\Phi$, we have
\[
  R_j(\alpha,\beta)
  =\sum_{h\in[q]^j}\big\langle f(Y(\sigma(h)\alpha)),\,f'(Y(\sigma(h)\beta))\big\rangle
  =\langle\mathbf F_\alpha,\mathbf F'_\beta\rangle .
\]
So Merlin can compute many entries of $R_j$ at once by multiplying a
matrix whose rows are vectors $\mathbf F_\alpha$ by a matrix whose
columns are vectors $\mathbf F'_\beta$.

Now we bound the cost of computing these vectors. By
\cref{fact:Y-sys} and the linearity of $f$, we have
$f(Y(\sigma(h)\alpha))=\sum_{\alpha'\in\src(\alpha)}f(y_{h\alpha'})$,
and similarly for $f'$, where Merlin already computed the vectors
$f(y_p)$ and $f'(y_p)$ in the first step. Write
$\nu_\alpha:=|\src(\alpha)|$. Since keys correspond to tuples of
distinct supports, \cref{lem:code}(a) gives
\begin{equation}\label{eq:merlin-keys}
  \sum_\alpha\nu_\alpha\le L^{m-j}\le\frac{\Gamma K}{P},
\end{equation}
where the last inequality follows from $L\ge q$. Therefore, computing
all the vectors $\mathbf F_\alpha$ and $\mathbf F'_\alpha$ takes time
$O(P\sum_\alpha\nu_\alpha F)\le O(\Gamma KF)=K^{1+o(1)}F$. The entries
of $W$ that Merlin sends can be computed similarly, by summing the
chunk vectors over their supports. This takes $O(L^md)$ time.

\emph{Computing the entries of $R_j$.}
Consider $j$ with $P=q^j>A$, and let $k:=PF$. Recall that Merlin sends
$R_j(\alpha,\beta)$ only when $P\nu_\alpha\nu_\beta>D$. We group the
keys by the sizes of their supports: for each power of two $x$, let
\[
  \mathcal K_x:=\{\alpha:\;x\le\nu_\alpha<2x\}.
\]
Merlin only needs the pairs of classes $\mathcal K_x,\mathcal K_y$
with $4Pxy>D$, since no other pair contains keys with
$P\nu_\alpha\nu_\beta>D$. For such a pair, let $r:=|\mathcal K_x|$ and
$c:=|\mathcal K_y|$, let $M_x$ be the $r\times k$ matrix whose rows
are the vectors $\mathbf F_\alpha$ for $\alpha\in\mathcal K_x$, and
let $M'_y$ be the $k\times c$ matrix whose columns are the vectors
$\mathbf F'_\beta$ for $\beta\in\mathcal K_y$. Then the entries
$R_j(\alpha,\beta)$ with $\alpha\in\mathcal K_x$ and
$\beta\in\mathcal K_y$ are the entries of the product $M_xM'_y$,
which has shape $\langle r,k,c\rangle$.

\begin{claim}\label{clm:prover-shape}
  Let $u:=K/P$, $b:=\min\{B,u\}$ and $J:=4\Gamma^2$. Then
  \[
    r,c\le Ju,\qquad rc\le Jub,\qquad k\ge b^2,\qquad uk\ge b^4.
  \]
\end{claim}
\begin{proof}[Proof of \cref{clm:prover-shape}]
  We show each inequality:
  \begin{itemize}
  \item \emph{$r,c\le Ju$.} Every key $\alpha\in\mathcal K_x$ has
    $\nu_\alpha\ge x$, so by \eqref{eq:merlin-keys} we have
    \[
      r\cdot x\;\le\;\sum_\alpha\nu_\alpha\;\le\;\frac{\Gamma K}{P}=\Gamma u .
    \]
    So $r\le\Gamma u/x\le Ju$, and similarly $c\le\Gamma u/y\le Ju$.
  \item \emph{$rc\le Jub$.} By the previous item, we have
    $rc\le\Gamma^2u^2/(xy)\le\Gamma^2u^2$. Since $4Pxy>D$ and $K/D=B$,
    we also have
    \[
      rc\;\le\;\frac{\Gamma^2u^2}{xy}\;<\;\frac{4\Gamma^2u^2P}{D}
      \;=\;4\Gamma^2u\cdot\frac{K}{D}\;=\;4\Gamma^2uB .
    \]
    So $rc\le4\Gamma^2u\cdot\min\{u,B\}=Jub$.
  \item \emph{$k\ge b^2$.} Recall that $F\ge BH$ (see the proof of
    \cref{lem:chunk}(c)), that $A=B/S$, and that $H\ge S$. So
    \[
      k\;=\;PF\;>\;A\cdot BH\;=\;\frac{B^2H}{S}\;\ge\;B^2\;\ge\;b^2 .
    \]
  \item \emph{$uk\ge b^4$.} By the second term in the definition of
    $\tau$, we have $B^4=T^4S^4/\tau^4\le TS^2/H$. So
    \[
      uk\;=\;KF\;\ge\;KBH\;=\;TH\;\ge\;\frac{TS^2}{H}\;\ge\;B^4\;\ge\;b^4 .
    \]
  \end{itemize}
\end{proof}

The entries of the vectors $\mathbf F_\alpha$ and $\mathbf F'_\beta$
are integers with $O(\log T)$ bits (as in the proof of
\cref{lem:bits}). So by \cref{clm:prover-shape} and \cref{lem:inner},
Merlin can compute this product in time
\[
  O\big(J\cdot uk\cdot b^{\xi-4+\eps}\big)\cdot\polylog(T)
  \le T^{o(1)}KFB^{\xi-4+\eps},
\]
where we use $uk=KF$, $b\le B$ and $J=K^{o(1)}$. There are only
$O(m^2\log^2 L)=K^{o(1)}$ pairs of classes, so the total time for this
$j$ is $T^{o(1)}KFB^{\xi-4+\eps}$.

\emph{Total running time.}
Summing over all $j$, the time needed to compute Merlin's
message is at most
$\widetilde O(TS+TH)+K^{1+o(1)}F+T^{o(1)}KFB^{\xi-4+\eps}$. Since
$F=\widetilde O(BH)$ and $KB=T$, we have $KF=\widetilde O(TH)$.
Therefore, the total running time is $T^{o(1)}THB^{\xi-4+\eps}$.

It remains to express this bound in terms of $T$, $N$, and $S$. By the
definition of $B$ and the second term in the definition of $\tau$,
$B=TS/\tau\le T^{1/4}S^{1/2}N^{-1/8}\le T^{1/4}S^{1/4}$, where the
last inequality uses $S\le N^{1/2}$. Taking $\eps\le 3$ (so that
$\xi-4+\eps\le4$), we obtain
\[
  THB^{\xi-4+\eps}\le T^{1+(\xi-4+\eps)/4}\,HS^{(\xi-4+\eps)/4}
  \le T^{\xi/4+\eps/4}N^{1/2}S .
\]
Since $\eps>0$ can be arbitrarily small, the $T^{o(1)}$ factors can be
absorbed into the exponent of $T$. Hence, for every $\eps>0$, Merlin
can compute his message in time $T^{\xi/4+\eps}N^{1/2}S$. Since we can
take $\xi$ arbitrarily close to $49/12$, this is at most
$T^{49/48+\eps}N^{1/2}S$ for every $\eps>0$. Finally, using $T=O(t)$
and $N^{1/2}\le2\sqrt n\,S$ from \cref{sec:setup}, this is at most
$t^{49/48+\eps}n^{1/2}\poly(s+\log t)$.

\paragraph{Obtaining the bounds in \Cref{thm:fast-ma-precise}.} If
$\tau\ge T$, Arthur simulates $\mathcal{M}$ directly in time
$T\polylog(T)\le \tau\polylog(T)$ and Merlin sends nothing. Otherwise, as
shown above, Merlin's message length is $\tau\cdot T^{o(1)}$, and for
every $\eps>0$, Arthur's running time is at most $\tau\cdot T^{\eps}$. Since $T=O(t)$
and the padded input length is at most $4\max\{n,S^2\}$, $\tau$ is
within a constant factor of the maximum in the theorem statement. So for every
$\eps>0$, Merlin's message length and Arthur's running time are both
at most
\[
  \max\Bigl\{N,\; t^{3/4}N^{1/8}S^{1/2},\; \min\bigl\{t^{1/3}N^{2/3}S^{1/6},\,t^{2/3}N^{1/4}S^{1/3}\bigr\}\Bigr\}\cdot t^{\eps},
\]
where $N=\max\{n,S^2\}$ as in the statement. Arthur uses
$\mu=(2+o(1))\log_2K\le(2+\eps)\log t$ random bits, since $K\le
T$. Merlin's running time is
$t^{49/48+\eps}n^{1/2}\poly(s+\log t)$, as shown above.

\paragraph{Obtaining the bounds in \Cref{thm:fast-ma}.}
Suppose that $t=n^{\omega(1)}$ and $s=t^{o(1)}$, so that $N$ and $S$
are $T^{o(1)}$ and $\tau=T^{3/4+o(1)}$. \Cref{thm:fast-ma-precise}
gives bounds with a factor of $t^{\eps}$ for every $\eps>0$, while
\Cref{thm:fast-ma} claims a single protocol with factors of
$t^{o(1)}$. The factor of $t^{\eps}$ comes only from the fast matrix
multiplication algorithms that Arthur and Merlin use, which are
different for each $\eps$. In this setting, we can replace these algorithms by ones that
do not depend on $\eps$:
\begin{itemize}[nosep]
\item Arthur uses fast matrix multiplication only in \cref{lem:batch},
  to multiply the $H\times H$ matrix $X$ by a matrix with $H$ rows and
  at most $AB$ columns. He can instead compute each entry of this
  product directly from its definition, which takes $O(H^2\cdot AB)$
  operations in total. This is fast enough: since
  $\tau^2\ge T^{3/2}N^{1/4}S$, we have
  \[
    H^2\cdot AB=\frac{NT^2S}{\tau^2}\le T^{1/2}N^{3/4}=T^{1/2+o(1)}\le\tau .
  \]
\item Merlin's message is the same for every $\eps$, and only the
  algorithm that computes it changes. There is a single algorithm that
  achieves the bounds of \cref{lem:rect-mm} with a factor of
  $T^{o(1)}$ in place of $h^{\eps}$ (we sketch it in
  Appendix~\ref{app:mm}). With this algorithm, Merlin's running time
  is $t^{49/48+o(1)}$.
\end{itemize}
So Merlin's message length and Arthur's running time are both
$\tau\cdot T^{o(1)}=t^{3/4+o(1)}$, Arthur uses
$\mu=(2+o(1))\log_2K\le(2+o(1))\log t$ random bits, and Merlin's
running time is $t^{49/48+o(1)}$, as claimed in \Cref{thm:fast-ma}.

We end this section with a remark on improving Merlin's running time.

\begin{remark}[A faster Merlin from faster matrix multiplication]\label{rem:merlin-conditional}
  Merlin's running time is determined by $\xi$, the exponent for
  multiplying binary matrices of shape $\langle h,h^3,h\rangle$ over
  the integers. By a recent lower bound~\cite[Theorem~1]{VW26},
  which builds on~\cite{OAI26lb}, the exponent $49/12$ is optimal for
  \emph{arithmetic circuits}.
  However, this lower bound does not rule out faster algorithms (in a standard random-access model of computation) for
  binary matrices. If binary matrices of this shape can be multiplied
  in $h^{4+o(1)}$ time, then Merlin's running time is $t^{1+o(1)}$
  when $n$ and $s$ are $t^{o(1)}$. For this, it suffices to multiply
  two $h\times h$ binary matrices over the integers in $h^{2+o(1)}$
  time, since a product of shape $\langle h,h^3,h\rangle$ is a sum of
  $h^2$ products of $h\times h$ matrices.
\end{remark}

\section{Applications of the Protocol}\label{sec:consequences}
\subsection{Corollaries for $\sharpcsat$ and $\TQBF$}\label{sec:fm-corollaries}
We give fast MA protocols for $\sharpcsat$ and $\TQBF$ as corollaries
of \cref{thm:fast-ma}. 

\begin{corollary}[\Cref{cor:sharp-sat}, restated]
Let $C$ be a circuit with $n$ inputs and $2^{o(n)}$ gates. There is an MA protocol for determining the number of satisfying assignments of $C$ where Merlin's message length and Arthur's running time are both $2^{(3/4+o(1))n}$, and Merlin's running time is $2^{(49/48+o(1))n}$.
\end{corollary}

\begin{proof}[Proof of \Cref{cor:sharp-sat}]
  Fix a nondecreasing, time-constructible function $g(n)=2^{o(n)}$.
  Let $\lang$ be the language consisting of pairs $(C,k)$ such that
  $C$ is a circuit of size at most $g(n)$ with exactly $k$ satisfying
  assignments, padded to length $N=n^2g(n)$.

  We can decide $\lang$ by enumerating over all $2^n$ assignments to
  $C$. This takes time $t=2^n\poly(g(n))=2^{(1+o(1))n}$ and space
  $s=O(g(n))=2^{o(n)}$. Since $\log N=o(n)$, we have $t=N^{\omega(1)}$
  and $s=t^{o(1)}$, so
  \cref{thm:fast-ma} applies, giving an MA protocol for $\lang$ where
  Merlin's message length and Arthur's running time are both
  $t^{3/4+o(1)}=2^{(3/4+o(1))n}$, and Merlin's running time is 
  $2^{(49/48+o(1))n}$.

  Then to verify that the number of satisfying assignments of $C$ is
  $k$, we have Merlin send $k$ together with an MA proof that
  $(C,k)\in\lang$, which Arthur checks using the protocol
  above. Merlin can compute $k$ in time $2^{(1+o(1))n}$.
\end{proof}

\begin{corollary}[\Cref{cor:qbf}, restated]
There is an MA protocol for deciding whether a QBF on a circuit $C$ of size $2^{o(n)}$ is True, where Merlin's message length and Arthur's running time are both $2^{(3/4+o(1))n}$, and Merlin's running time is $2^{(49/48+o(1))n}$.
\end{corollary}

\begin{proof}[Proof of \Cref{cor:qbf}]
  Fix a nondecreasing, time-constructible function $g(n)=2^{o(n)}$.
  Let $\lang$ be the language consisting of true QBFs with $n$
  variables and circuits of size at most $g(n)$, padded to length
  $N=n^2g(n)$.

  We can decide $\lang$ by recursively evaluating the quantifier tree:
  at each variable, we combine the two possible assignments using OR
  or AND, depending on its quantifier, and at each leaf we evaluate
  $C$. This can be done in time $t=2^n\poly(N)=2^{(1+o(1))n}$ and
  space $s=O(N)=2^{o(n)}$. Since $\log N=o(n)$, we have
  $t=N^{\omega(1)}$ and $s=t^{o(1)}$, so \cref{thm:fast-ma} applies,
  giving an MA protocol with the desired parameters.
\end{proof}

\subsection{A Fast MA Protocol for Time-Bounded One-Tape Computations}\label{sec:one-tape}
Here we give our fast MA protocol for time-bounded one-tape computations. 

\begin{theorem}[\Cref{thm:one-tape}, restated]
Let $\lang\in\onetape[t(n)]$ for a time-constructible $t(n)\ge n$. For every $\eps>0$, $\lang$ has an MA protocol where Merlin's message length and Arthur's running time are both $\max\{t^{12/13},n\}\,t^{\eps}$.
\end{theorem}

We use the crossing-sequence simulation in \cite[Lemma~7.1]{Wil13b},
which replaces the tape of a one-tape machine by a nondeterministic
guess. The lemma there is just stated for time $n^a$ and space $n^s$,
though its proof also yields the following:

\begin{lemma}[\cite{Wil13b}]\label{lem:crossing}
  Let $\lang\in\onetape[t(n)]$ for a time-constructible $t(n)\ge n$,
  and let $1\le b(n)\le t(n)$. Then there are a language
  $\lang_D\in\DTISP[\softO(t),\softO(b)]$ and a function
  $G(n)=\softO(t/b)$ such that $x\in\lang$ if and only if
  $(x,y)\in\lang_D$ for some $y\in\{0,1\}^{G(n)}$.
\end{lemma}

\begin{proof}[Proof of \Cref{thm:one-tape}]
  Fix $1\le b\le t$, to be chosen below, and let $\lang_D$ and $G$ be
  as in \cref{lem:crossing}.

  We first apply \Cref{thm:fast-ma-precise} to $\lang_D$. The length
  of an input to $\lang_D$ is $n+G=\softO(n+t/b)$, and the size of a
  configuration is $S=\softO(b)$. So setting $h=\max\{n,t/b,b^2\}$,
  the parameter $N=\max\{n+G,S^2\}$ in \Cref{thm:fast-ma-precise} is
  $\softO(h)$. Applying the theorem gives an MA protocol for $\lang_D$
  with Merlin's message length and Arthur's running time at most
  \[
    \max\Bigl\{
    h,\;
    t^{3/4}h^{1/8}b^{1/2},\;
    \min\bigl\{t^{1/3}h^{2/3}b^{1/6},\,t^{2/3}h^{1/4}b^{1/3}\bigr\}
    \Bigr\}t^\eps,
  \]
  where we absorb polylogarithmic factors into $t^\eps$.

  To obtain a protocol for $\lang$, we have Merlin send $y$ together
  with an MA proof that $(x,y)\in \lang_D$, which Arthur verifies
  using the protocol above. Completeness and soundness follow from
  those of the protocol for $\lang_D$. The additional
  $G=\softO(t/b)$ bits are within the stated bound.

  Now we choose $b$. If $n\le t^{12/13}$, take $b=t^{1/13}$. Then
  $h=t^{12/13}$, and we have
  \[
    h=t^{12/13},\qquad
    t^{3/4}h^{1/8}b^{1/2}=t^{47/52},\qquad
    t^{2/3}h^{1/4}b^{1/3}=t^{12/13},
  \]
  so the bound above is at most $t^{12/13}\cdot t^\eps$.

  Otherwise, take $b=t/n$. Since $n>t^{12/13}$, we have $b<t^{1/13}$,
  so $b^2\le n$ and $h=n$. Then we have
  \[
    h=n,\qquad
    t^{3/4}h^{1/8}b^{1/2}=t^{5/4}n^{-3/8},\qquad
    t^{2/3}h^{1/4}b^{1/3}=t\,n^{-1/12}.
  \]
  The second quantity is at most $n$ since $n\ge t^{10/11}$, and the
  third is at most $n$ since $n\ge t^{12/13}$. So the bound above is
  at most $n\cdot t^\eps$.

  Thus Merlin's message length and Arthur's running time are both at
  most $\max\{t^{12/13},n\}\,t^\eps$, as desired.
\end{proof}

\subsection{A Superquadratic Time-Space Lower Bound on $\MATIME[n]$}\label{sec:linear-lb}
In this section, we present our superquadratic time-space lower bound on $\MATIME[n]$.

\begin{theorem}[\Cref{thm:linear-lb}, restated]
There exists $\delta > 0$ such that there are problems solvable with Merlin-Arthur protocols in $O(n)$ time that cannot be solved by any algorithm running in $n^{2+\delta}$ time and $n^{\delta}$ space.
\end{theorem}

That is, $\MATIME[n]\nsubseteq\DTISP[n^{2+\delta},n^\delta]$ for some
$\delta>0$.

We prove the theorem using the alternation-trading proofs paradigm (\cite{Wil13b}). Suppose that $\MATIME[n]$ can be simulated deterministically in time $n^{2+\delta}$ and space $n^\delta$, for some small $\delta>0$, i.e., 
\begin{equation}\label{eq:lb-assumption}
  \MATIME[n]\subseteq\DTISP[n^{c},n^{\eta}],
  \qquad\text{where } c:=2+\delta \text{ and } \eta:=\delta .
\end{equation}
We combine two rules: 
\begin{enumerate}
    \item  a standard ``speedup'' rule, which reduces the running time of a $\DTISP$ computation by introducing quantifiers, and 
    \item a new ``slowdown'' rule which uses our MA protocol from \Cref{thm:fast-ma-precise} to remove quantifiers from a computation.
 \end{enumerate} 
By repeatedly applying these rules, we obtain a $\DTISP$ simulation with
a strictly smaller time exponent. We then use padding to derive a contradiction to the nondeterministic time
hierarchy theorem.

We use the alternation trading notation from \cite{Wil13b}. An expression of the form
\[
(Q_1 n^{a_1})_{b_1}\cdots
(Q_k n^{a_k})_{b_k}\DTISP[n^{d},n^\sigma]
\]
denotes the class of languages solvable by the following kind of machine. On an input of length $n$, let $z_0$ be the input. For each $i=1,\ldots,k$, the $i$th quantifier
block guesses an $n^{a_i}$-bit string $y_i$, according to $Q_i\in\{\exists,\forall\}$, and produces a string $z_i$ of length at
most $n^{b_i}$ by copying bits from $(z_{i-1},y_i)$. Finally, a $\DTISP$ machine decides whether to accept $z_k$, using time
$n^d$ and space $n^\sigma$, where $\sigma\ge 0$ is a parameter that we fix later. We let $\overline Q$ denote the
opposite quantifier of $Q\in\{\exists,\forall\}$.

We first show that our assumption~\eqref{eq:lb-assumption} implies a
similar containment for $\MATIME[n^\lambda]$ for every constant
$\lambda\ge1$.

\begin{lemma}[Padding]\label{lem:padding}
Assume \eqref{eq:lb-assumption}. Then for every constant
$\lambda\ge1$, we have
$\MATIME[n^\lambda]\subseteq\DTISP[n^{c\lambda},n^{\eta\lambda}]$.
\end{lemma}

\begin{proof}
Let $L\in\MATIME[n^\lambda]$, and define the padded language
\[
L'=\{w0^{\lceil |w|^\lambda\rceil-|w|}:w\in L\}.
\]
An MA verifier for $L'$ checks that its input is properly padded, then
runs the MA protocol for $L$ on the original input $w$. If $w$ has
length $N$, then the padded input has length
$\lceil N^\lambda\rceil$, so Merlin's message length and Arthur's
running time are linear in the length of the padded input. Thus
$L'\in\MATIME[n]$.

By our assumption, $L'$ has a deterministic algorithm running in time
$n^c$ and space $n^\eta$.  To decide $L$ on input $w$ of length $N$,
we simulate this algorithm on the padded input
$w0^{\lceil N^\lambda\rceil-N}$. Whenever the algorithm reads a
position beyond the end of $w$, we return $0$.  The resulting
simulation runs in time $N^{c\lambda}$ and space $N^{\eta\lambda}$.
\end{proof}

We now state the speedup and slowdown rules used in the proof. We
state them for the last quantifier block of an expression (they apply
in the same way when there are other quantifier blocks preceding it).
The slowdown rule uses the function
\[
h(u)=\max\left\{
1,\frac{3u}{4}+\frac18,\frac{u}{3}+\frac23
\right\}.
\]

\begin{lemma}[Alternation-trading rules]
\label{lem:alternation-rules}
The following rules hold.

\begin{enumerate}
\item \textbf{Speedup.}
For $0\le x\le d-1$ and $b\ge \sigma$,
\[
(Qn^a)_b \DTISP[n^{d},n^\sigma]
\subseteq
(Qn^{\max\{a,x+\sigma\}})_{\max\{b,x+\sigma\}}
(\overline Q n^0)_b \DTISP[n^{d-x},n^\sigma].
\]
Also,
\[
\DTISP[n^{d},n^\sigma]\subseteq
(Qn^{x+\sigma})_{\max\{1,x+\sigma\}}
(\overline Q n^0)_1 \DTISP[n^{d-x},n^\sigma].
\]

\item \textbf{MA slowdown.}
Assume \eqref{eq:lb-assumption}. Suppose $d\ge b>0$, $b\ge 2\sigma$, and the
input to the last quantifier block has length
at most $n^B$, where $B\ge 1$.
Let
\[
p=\max\left\{
a,b,B,bh(d/b)+\frac{\sigma}{2}
\right\}.
\]
Then, for every $\eps>0$,
\[
(Qn^a)_b \DTISP[n^{d},n^\sigma]
\subseteq
\DTISP[n^{c(p+\eps)},n^{\eta(p+\eps)}].
\]
\end{enumerate}
\end{lemma}

This speedup rule as stated is from \cite[Lemma 3.3]{Wil13b}.
The idea is to guess configurations at the boundaries
of $n^x$ segments of a $\DTISP$ computation,
then use the opposite quantifier to select a segment
to verify. This reduces the $\DTISP$ running
time, but it introduces another quantifier block.

The slowdown rule follows from our MA protocol.  The standard slowdown
rule simulates the final $\DTISP$ computation directly, whereas we first
apply \Cref{thm:fast-ma-precise} to obtain a faster MA protocol for this computation.
We then combine the last existential quantifier block with Merlin's
message in the MA protocol and use the assumed $\DTISP$
simulation of MA to eliminate the quantifier block.

\begin{proof}[Proof of the MA slowdown rule]
First suppose $Q=\exists$. The final $\DTISP$
computation runs on an input of length $m=n^b$,
in time $t=m^{d/b}$ and space $S=m^{\sigma/b}$.
Since $b\ge 2\sigma$, we have $S^2\le m$.
Fix $\eps>0$. By \Cref{thm:fast-ma-precise}, applied with $\eps/d$
in place of $\eps$ so that the factor $t^{\eps/d}$ equals $n^{\eps}$,
this computation has an MA protocol with Merlin's message length and
Arthur's running time both at most
\[
\begin{aligned}
&\max\left\{
m,\,
t^{3/4}m^{1/8}S^{1/2},\,
t^{1/3}m^{2/3}S^{1/6}
\right\}\cdot n^{\eps}\\
&\qquad\le n^{bh(d/b)+\sigma/2+\eps}.
\end{aligned}
\]
Here we bound the minimum in the third term of
\Cref{thm:fast-ma-precise} by $t^{1/3}m^{2/3}S^{1/6}$.

We combine the existential guess with Merlin's
message in this MA protocol. On an input of length
$n^B$, Merlin sends the $n^a$-bit string guessed
by the quantifier block, together with the message
for the MA protocol. Arthur computes the resulting
$n^b$-bit input to the final $\DTISP$ computation and
runs the MA verifier. Merlin's message length and Arthur's running
time are at most $n^{p+\eps}$. So \cref{lem:padding}, applied to
inputs of length $n^B$ with $\lambda=(p+\eps)/B$, gives a $\DTISP$
algorithm running in time $n^{c(p+\eps)}$ and space
$n^{\eta(p+\eps)}$.

For $Q=\forall$, we apply the same argument to
the complement of the final $\DTISP$ computation,
and then complement the resulting $\DTISP$
algorithm.
\end{proof}

\paragraph{Removing quantifier blocks.} We now show how to
combine the speedup and slowdown rules to remove quantifier blocks one
at a time. The idea is to first reduce the running time of the final
$\DTISP$ computation without removing the preceding quantifier
block. This allows us to subsequently remove that block more
cheaply, in a way that can be repeated for the remaining blocks.

To keep the calculations readable, we first carry out the argument
with $\delta=0$ and $\eps=0$, that is, with $c=2$ and
$\sigma=\eta=0$. In the proof of \Cref{thm:linear-lb}, we explain why
the argument still goes through for sufficiently small $\delta>0$ and
$\eps>0$.

\begin{lemma}[Reducing the running time]\label{lem:lb-reduce}
  Let $x\ge1$ and $\tau\ge2$, and let
  \[
  \psi(\tau):=2h(\tau-1)
  =\max\left\{
  2,\frac32\tau-\frac54,\frac23(\tau+1)
  \right\}.
  \]
  Then $(Qn^x)_x\DTISP[n^{\tau x},n^\sigma]\subseteq(Qn^x)_x\DTISP[n^{\psi(\tau)x},n^\sigma]$. Moreover,
  we have $2<\psi(\tau)<\tau$ for $2<\tau<5/2$.
\end{lemma}
\begin{proof}
  Applying the speedup rule with parameter $x$, followed by the MA
  slowdown rule to remove the newly introduced quantifier block, gives
  \[
  (Qn^x)_x\DTISP[n^{\tau x},n^\sigma]
  \subseteq
  (Qn^x)_x(\overline Qn^0)_x\DTISP[n^{(\tau-1)x},n^\sigma]
  \subseteq
  (Qn^x)_x\DTISP[n^{\psi(\tau)x},n^\sigma].
  \]
  Here the slowdown rule has $p=x\,h(\tau-1)$, so the resulting
  time exponent is $cp=\psi(\tau)x$. For the second claim, let
  $2<\tau<5/2$. Then each of the three terms of $\psi(\tau)$ is less
  than $\tau$ (the second since $\tau<5/2$, and the third since
  $\tau>2$), and the third term is more than $2$.
\end{proof}

So by repeatedly applying \cref{lem:lb-reduce}, we can reduce the
running time of the final $\DTISP$ computation while preserving the
last quantifier block. We now show how this allows us to remove the
last quantifier block. Set
\[
r=\frac57,\qquad
R=\frac{341}{140},\qquad
q=\frac{21}{10},\qquad
K=\frac{R}{r}=\frac{341}{100}.
\]
These constants satisfy
\[
\psi^6(R)<q,\qquad
\frac1r<h(q),\qquad
2h(q)<K,
\]
as verified in \Cref{app:numbers}.

\begin{lemma}[Removing a quantifier block]\label{lem:lb-remove}
  For every $x\ge1$, we have
  \[
  (Q'n^{x/r})_{x/r}(Qn^x)_x\DTISP[n^{Rx},n^\sigma]
  \subseteq
  (Q'n^{x/r})_{x/r}\DTISP[n^{Rx/r},n^\sigma].
  \]
\end{lemma}
\begin{proof}
  Applying \cref{lem:lb-reduce} six times, and then increasing the
  running time bound of the final $\DTISP$ computation (using
  $\psi^6(R)<q$), we see that the left-hand side is contained in
  \[
  (Q'n^{x/r})_{x/r}(Qn^x)_x\DTISP[n^{qx},n^\sigma].
  \]
  We now apply the MA slowdown rule
  to remove the last quantifier block. Since $h(q)>1/r$, the slowdown rule
  has $p=\max\{x,x/r,xh(q)\}=xh(q)$, so we obtain a final
  $\DTISP$ computation with time exponent $2h(q)x$. Since $2h(q)<K$,
  this is at most $Kx=Rx/r$.
\end{proof}

After we apply \cref{lem:lb-remove}, the remaining expression has the
same form as before, with $x$ replaced by $x/r$, so we can apply the
lemma repeatedly. To prove \Cref{thm:linear-lb}, we apply the speedup
rule $k$ times to a $\DTISP$ computation with running time $n^{d_0}$,
then remove the resulting quantifier blocks one at a time, until we
are left with running time $n^{d_1}$ for some $d_1<d_0$. This
contradicts the nondeterministic time hierarchy theorem.

\begin{proof}[Proof of \Cref{thm:linear-lb}]
Suppose for contradiction that \eqref{eq:lb-assumption} holds for a
sufficiently small $\delta>0$. We first consider the case
$c=2$ and $\sigma=\eta=0$, ignoring the $\eps$ in the slowdown rule. Let $k=11$ and set
\[
x_j=r^{j-k},\qquad
d_0=1+\sum_{j=1}^k x_j,\qquad
d_1=Kx_1.
\]
We will show that the rules give
$\DTISP[n^{d_0},n^\sigma]\subseteq \DTISP[n^{d_1},n^\sigma]$, where
$d_1<d_0$. At the end of the proof, we derive a contradiction from a
containment of this form.

Starting from $\DTISP[n^{d_0},n^\sigma]$, we apply the speedup rule successively with
parameters $x_1,x_2,\ldots,x_k$. The first application uses the second
form of the speedup rule in \Cref{lem:alternation-rules}, and each
subsequent application uses the first form. This gives
\[
(Q_1n^{x_1})_{x_1}\cdots
(Q_kn^{x_k})_{x_k}
(\overline Q_k n^0)_1\DTISP[n^{1},n^\sigma],
\]
where the quantifiers alternate. These applications are possible
because, before the $j$th application, the exponent of the final
$\DTISP$ computation is $1+\sum_{i=j}^k x_i\ge x_j+1$.

Since $x_k=1$, we can apply the MA slowdown rule to remove the final
quantifier block $(\overline Q_k n^0)_1$. This gives a final $\DTISP$
computation $\DTISP[n^{2},n^\sigma]$, which is contained in $\DTISP[n^{R},n^\sigma]$ since $R>2$. The
remaining expression now ends in $(Q_kn^{x_k})_{x_k}\DTISP[n^{Rx_k},n^\sigma]$.

Recall that $x_{j-1}=x_j/r$. By \cref{lem:lb-remove}, we can remove
the last quantifier block and obtain an expression ending in
$(Q_{k-1}n^{x_{k-1}})_{x_{k-1}}\DTISP[n^{Rx_{k-1}},n^\sigma]$. We repeat this procedure
to remove the remaining quantifier blocks, in the order
$k-1,k-2,\ldots,1$. For the first block, the preceding input has
length $n$, and the same argument applies. After removing all the
quantifier blocks, we obtain a final $\DTISP$ computation with time
exponent at most $d_1=Kx_1$.

On the other hand, we have $d_0=1+x_1\sum_{i=0}^{k-1}r^i$, and for our
choice of $k=11$ we have $\sum_{i=0}^{k-1}r^i>K$, as verified in
\Cref{app:numbers}. Thus $d_1<d_0$, and we have shown that
$\DTISP[n^{d_0},n^\sigma]\subseteq \DTISP[n^{d_1},n^\sigma]$.

We next show that the argument also works for sufficiently small
$\delta>0$ and $\eps>0$. Recall that $c=2+\delta$ and $\eta=\delta$,
and set $\sigma=\eta d_0$. The speedup rule now produces quantifier
blocks with exponents $x_j+\sigma$, and each slowdown adds $\eps$ to
the exponent. We can apply the same sequence of speedup and slowdown
rules as above, with slightly larger running time and space bounds.

For sufficiently small $\delta>0$, the exponents at each step are
close to their values when $\delta=0$. In the argument above, the
running time bounds are strictly smaller than the bounds we need, so
these inequalities continue to hold for small $\delta$. The conditions
required to apply the speedup and slowdown rules also remain
satisfied. Finally, each $\DTISP$ simulation uses space at most
$n^\sigma$, and the last simulation uses space at most
$n^{\eta d_1}$. We verify these claims in \Cref{app:numbers}.

It follows that, for sufficiently small $\delta>0$ and $\eps>0$, the
same argument gives
\[
  \DTISP[n^{d_0},n^{\eta d_0}]\subseteq\DTISP[n^{d_1},n^{\eta d_1}],
\]
where $d_1<d_0$.

We now derive a contradiction from this containment. Let
$\rho=d_1/d_0<1$. By padding inputs from length $n$ to length
$n^{T/d_0}$, the containment above implies
\[
  \DTISP[n^{T},n^{\eta T}]\subseteq\DTISP[n^{\rho T},n^{\eta\rho T}]
\]
for every $T\ge d_0$. Furthermore, a nondeterministic computation can
be expressed as an MA protocol in which Merlin sends the
nondeterministic choices and Arthur checks them deterministically, so
our assumption~\eqref{eq:lb-assumption} and \cref{lem:padding} imply
$\NTIME[n^T]\subseteq\DTISP[n^{cT},n^{\eta cT}]$. Choose a constant
$\ell$ such that $c\rho^\ell<1$. Applying the containment above $\ell$
times gives
\[
\NTIME[n^T]
\subseteq\DTISP[n^{cT},n^{\eta cT}]
\subseteq\DTISP[n^{c\rho^\ell T},n^{\eta c\rho^\ell T}]
\subseteq\NTIME[n^{\theta T}]
\]
for some $\theta<1$ and sufficiently large $T$. This contradicts the
nondeterministic time hierarchy theorem.
\end{proof}

\printbibliography

\appendix

\section{Omitted Proofs}\label{app:code}
This appendix contains the proofs that we omitted from
\Cref{sec:fast-ma,sec:consequences}.

\subsection{The Subset-Sum Code}\label{app:subset-sum}

Here we prove \cref{lem:code} and \cref{lem:robust} (using
\cref{lem:robust-field}) from \Cref{sec:code}. 

\subsubsection{Filters from Reed--Solomon Codes}

\begin{lemma}[Filters]\label{lem:filter}
Let $n\ge2$ and $\ell\ge1$ be integers. There exist a prime $p\le2\ell\lceil\log_2n\rceil$ and a family $\mathcal F=\{F_{a,b}\}_{(a,b)\in\mathbb F_p^2}$ of $p^2$ subsets of $[n]$ such that:

\begin{enumerate}[nosep,label=(\alph*)]
\item every $j\in[n]$ lies in exactly $p$ of the sets $F_{a,b}$, and given $j$, $a$ and $b$, one can decide whether $j\in F_{a,b}$ in $\polylog(n\ell)$ time;
\item every $Z\subseteq[n]$ with $1\le|Z|\le\ell$ is ``isolated'' by some $F\in\mathcal F$, meaning that $|F\cap Z|=1$.
\end{enumerate}
\end{lemma}

\begin{proof}
The sets come from a Reed--Solomon code: we identify each $j\in[n]$
with a polynomial $f_j$ of low degree, and we let $F_{a,b}$ be the set
of those $j$ with $f_j(a)=b$.

Let $r:=\lceil\log_2n\rceil$. By Bertrand's postulate, there is a
prime $p$ with $\ell r<p\le2\ell r$. For $j\in[n]$, let $f_j$ be the
polynomial over $\mathbb F_p$ whose coefficient of $x^i$ is the $i$-th
digit of $j-1$ in base $p$, for $i=0,1,\dots,r-1$. The number $j-1$
has at most $r$ digits in base $p$, since $j-1<n\le2^r\le p^r$. So
every $f_j$ has degree less than $r$, and distinct $j$ give distinct
polynomials. For $(a,b)\in\mathbb F_p^2$, we define
\[
F_{a,b}:=\{\,j\in[n]\;:\;f_j(a)=b\,\}.
\]

\emph{Proof of (a).} For each $a\in\mathbb F_p$, the element $j$ lies
in $F_{a,f_j(a)}$ and in no other set $F_{a,b}$. So $j$ lies in exactly
$p$ sets of $\mathcal F$, one for each $a$. To decide whether
$j\in F_{a,b}$, we compute the base-$p$ digits of $j-1$ and evaluate
$f_j(a)$ modulo $p$. This takes $O(r)$ arithmetic operations on
integers of $O(\log n+\log p)$ bits, which is $\polylog(n\ell)$ time
since $p\le2\ell r$.

\emph{Proof of (b).} Let $1\le|Z|\le\ell$, and fix any $j^\star\in Z$.
We look for a point $a$ at which $f_{j^\star}$ disagrees with $f_j$ for
every other $j\in Z$. For each $j\in Z\setminus\{j^\star\}$, the
difference $f_j-f_{j^\star}$ is a nonzero polynomial of degree less
than $r$, so it has at most $r-1$ roots in $\mathbb F_p$. In total,
these differences have at most $(\ell-1)(r-1)<p$ roots, so some
$a\in\mathbb F_p$ is not a root of any of them. Let $b:=f_{j^\star}(a)$.
Then $j^\star\in F_{a,b}$, while every other $j\in Z$ has $f_j(a)\ne b$.
That is, $F_{a,b}\cap Z=\{j^\star\}$.
\end{proof}

\subsubsection{An Isolation Lemma from Dispersers}

We use the following dispersers.

\begin{theorem}[Dispersers {\cite[Theorem~2]{TUZ07}}]\label{bb:disp}
  For all $n$, $k\le n$, and $\epsilon>0$, there is a bipartite graph with left side $[2^n]$, left degree $d=\poly(n)$, and right side $[R]$ with $R=\Omega(2^kd/n^3)$, such that every subset of at least $2^k$ left vertices has at least $(1-\epsilon)R$ distinct neighbors. Moreover, the neighbors of a given left vertex can be listed in $\poly(n)$ time.
\end{theorem}

Note that a set of exactly $2^k$ left vertices has at most $2^kd$ neighbors, so $R \le 2^kd/(1-\epsilon)$. We will use $\epsilon=1/2$ and restrict the left side to an initial segment of $[2^n]$, which preserves the property (for sets inside that segment).

\begin{lemma}[Isolation]\label{lem:isolation}
  For every $n\ge2$ there is an $h$ with $n\le h\le n\,\polylog(n)$ and a \emph{list} of sets $J_1,\dots,J_h\subseteq[n]$ (repetitions and empty sets allowed) such that:
  \begin{enumerate}[nosep,label=(\alph*)]
  \item The total size of all distinct nonempty sets in the list is at most $n\,\polylog(n)$, and the list of these sets together with the map $i\mapsto J_i$ can be computed in $n\,\polylog(n)$ time.
  \item For every nonempty $D\subseteq[n]$, we have
    $\Pr_{i\in[h]}\big[\,|J_i\cap D|=1\,\big]\ge\pi$, where
    $\pi\ge 1/\polylog(n)$ is a number that can be computed in
    $\polylog(n)$ time.
  \end{enumerate}
\end{lemma}

\begin{proof}
  Observe that if we did not need explicit sets, then random sets
  would suffice: a random set that contains each element of $[n]$ with
  probability about $1/|D|$ contains exactly one element of $D$ with
  constant probability. Since we need explicit sets, the idea is
  instead to imitate random sets, by using the neighborhoods of the
  right vertices of a disperser: most of these neighborhoods intersect
  $D$, and few of them intersect $D$ in more than $\polylog(n)$
  elements. To get from a few elements to exactly one, we intersect
  every neighborhood with every filter of
  Lemma~\ref{lem:filter}. Since we do not know $|D|$ in advance, we do
  this for every possible value of $|D|$ up to a factor of two.

Let $K:=\lfloor\log_2n\rfloor+1$. We say
that a nonempty set $D\subseteq[n]$ has \emph{scale} $k$ if
$2^{k-1}\le|D|<2^k$. Every such $D$ has a scale $k\in\{1,\dots,K\}$,
since $1\le|D|\le n<2^K$. For each scale $k$, we construct a family of
sets that isolates the sets of scale $k$, and then we combine these
families into one list.

Fix a scale $k$. We apply Theorem~\ref{bb:disp} with left side
$[2^{\lceil\log_2n\rceil}]$, with $2^{k-1}$ in place of $2^k$ (allowed,
since $2^{k-1}\le n\le2^{\lceil\log_2n\rceil}$), and with
$\epsilon=1/2$, and we restrict its left side to $[n]$. The result is
a bipartite graph $\Gamma_k$ with the following properties:
\begin{itemize}[nosep]
\item every left vertex $j\in[n]$ has degree $d_k=\polylog(n)$, and its neighbors can be listed in $\polylog(n)$ time;
\item the right side is $[R_k]$, where $2^{k-1}d_k/O(\log^3n)\le R_k\le2^kd_k$;
\item every set of at least $2^{k-1}$ left vertices has neighbors among at least $R_k/2$ right vertices.
\end{itemize}
For a right vertex $v$, we call its set of left neighbors
$N_k(v)\subseteq[n]$ its \emph{neighborhood}. We can compute all
neighborhoods in $n\,\polylog(n)$ time by listing the $nd_k$ edges and
sorting them by right endpoint.

Next, we intersect the neighborhoods with filters. Let
$\ell_k:=\lceil2^{k+2}d_k/R_k\rceil$, which is $O(\log^3n)$ by the
lower bound on $R_k$, and let $\mathcal F_k$ be the family of filters
that Lemma~\ref{lem:filter} gives for $n$ and $\ell_k$. This family
has $p_k^2$ members, where
$p_k\le2\ell_k\lceil\log_2n\rceil=\polylog(n)$ is its prime. We define
a \emph{slot} of scale $k$ to be a pair $(v,F)$ of a right vertex
$v\in[R_k]$ and a filter $F\in\mathcal F_k$, and we say that it
\emph{carries} the set $N_k(v)\cap F$. There are $R_kp_k^2$ slots of
scale $k$. We add dummy slots, which carry the empty set, until the
number of slots is a power of two $P_k$, so that
$P_k\le2R_kp_k^2\le2^{k+1}d_kp_k^2$, and we number the slots of scale
$k$ from $0$ to $P_k-1$.

Finally, we combine the scales into one list, in which every scale
has the same number of entries. Let $P$ be the least power of two with
$P\ge n$ and $P\ge P_k$ for every scale $k$. Since
$2^{k+1}\le2^{K+1}\le4n$, we have
$P\le2\max(n,\max_kP_k)\le8n\max_kd_kp_k^2$, and therefore
$n\le P\le n\,\polylog(n)$. The list has $h:=KP$ entries, so
$n\le h\le n\,\polylog(n)$, and it consists of one block of $P$
entries for each scale. For $x\in\{0,1,\dots,P-1\}$, entry number $x$
of the block of scale $k$ is the set carried by slot number
$(x\bmod P_k)$ of scale $k$. Since $P_k$ divides $P$, each slot of
scale $k$ appears exactly $P/P_k$ times in its block. So a uniformly
random entry of the list is the set carried by a uniformly random slot
of a uniformly random scale.

Now we prove the two parts of the lemma:
\begin{itemize}
\item[(a)] Every nonempty set in the list is carried by some
slot, so it suffices to bound the total size of the sets carried by
all slots. For a fixed scale $k$, this total size is
\[
\sum_{v\in[R_k]}\ \sum_{F\in\mathcal F_k}|N_k(v)\cap F|
\;=\;p_k\sum_{v\in[R_k]}|N_k(v)|
\;\le\;p_k\,n\,d_k .
\]
The equality holds because each element of $N_k(v)$ lies in exactly
$p_k$ filters by Lemma~\ref{lem:filter}(a), and the inequality holds
because $\sum_v|N_k(v)|$ is at most the number of edges of $\Gamma_k$,
which is $nd_k$. Summing over the $K$ scales, we get a total size of
at most $Kn\max_kp_kd_k=n\,\polylog(n)$. To compute the sets, for every
scale $k$, every right vertex $v$ and every element $j\in N_k(v)$, we
test for each of the $p_k^2$ filters $F$ whether $j\in F$, and if so,
we add $j$ to the set carried by $(v,F)$. Each test takes
$\polylog(n)$ time by Lemma~\ref{lem:filter}(a), since
$\ell_k=O(\log^3n)$, so this takes
$\sum_knd_k\cdot p_k^2\cdot\polylog(n)=n\,\polylog(n)$ time in total.
We then sort the nonempty sets that we obtained and remove
repetitions, which also takes $n\,\polylog(n)$ time, and we record for
each slot which of the distinct sets it carries. Given an entry of the
list, that is, a scale $k$ and a position $x$, we find its set by
computing $x\bmod P_k$, which gives its slot.
\item[(b)] Fix a nonempty $D\subseteq[n]$, and let $k$
be its scale. We call a right vertex $v$ of $\Gamma_k$ \emph{good} if
its neighborhood intersects $D$ in at least one and at most $\ell_k$
elements. More than a quarter of the right vertices are good, for the
following two reasons:
\begin{itemize}[nosep]
\item Since $|D|\ge2^{k-1}$, at least $R_k/2$ right vertices have a neighbor in $D$.
\item Exactly $|D|\,d_k<2^kd_k$ edges leave $D$, and a right vertex with more than $\ell_k$ neighbors in $D$ receives more than $\ell_k$ of these edges. So fewer than $2^kd_k/\ell_k$ right vertices have more than $\ell_k$ neighbors in $D$, and $2^kd_k/\ell_k\le R_k/4$ because $\ell_k\ge2^{k+2}d_k/R_k$.
\end{itemize}
Now let $v$ be a good vertex. The set $Z:=N_k(v)\cap D$ has
$1\le|Z|\le\ell_k$, so Lemma~\ref{lem:filter}(b) gives a filter
$F\in\mathcal F_k$ with $|F\cap Z|=1$. Since
$F\cap Z=(N_k(v)\cap F)\cap D$, the set carried by the slot $(v,F)$
isolates $D$. Different good vertices give different slots, so more
than $R_k/4$ of the $P_k\le2R_kp_k^2$ slots of scale $k$ carry a set
that isolates $D$. Recall that a uniformly random entry of the list
has scale $k$ with probability $1/K$, and that given this, it is
carried by a uniformly random slot of scale $k$. Therefore,
\[
\Pr_{i\in[h]}\big[\,|J_i\cap D|=1\,\big]\;\ge\;\frac1K\cdot\frac{R_k/4}{2R_kp_k^2}\;=\;\frac1{8Kp_k^2}.
\]
Since $K=O(\log n)$ and every $p_k$ is $\polylog(n)$, this probability
is at least $\pi:=\min_k1/(8Kp_k^2)\ge1/\polylog(n)$. This bound does
not depend on $D$, and we can compute it in $\polylog(n)$ time from
$K$ and the primes $p_k$.
\end{itemize}
\end{proof}

\subsubsection{Proof of \Cref{lem:code}}

\begin{proof}[Proof of \cref{lem:code}]
Let $J_1,\dots,J_h$ be the list and $\pi\ge1/\polylog(q)$ the number
given by Lemma~\ref{lem:isolation} for $n:=q$, and let
$a:=\lceil q/(\pi h)\rceil$. Note that $a\le1+1/\pi=\polylog(q)$, since
$h\ge q$. The supports of the code are the following sets:
\begin{itemize}[nosep]
\item for every $i\in[h]$, we take $a$ copies of $J_i$ if $J_i$ is
  nonempty, and $a$ copies of $\{1\}$ otherwise;
\item for every $j\in[q]$, we take the singleton $\{j\}$, so the code
  is systematic;
\item we add copies of $\{1\}$ until the block length $L$ is a power of
  two that is at least the total size of the distinct supports.
\end{itemize}
Now we verify properties (a) and (b) of \cref{lem:code}.
\begin{itemize}
\item[(a)] The distinct supports have total size at most $L$ by the
  choice of $L$.
\item[(b)] Let $\mathcal A$ be an abelian group, let $z\in\mathcal A^q$
  be nonzero, and let $D:=\{j:z_j\ne0\}$. By
  Lemma~\ref{lem:isolation}(b), for at least $\pi h$ indices
  $i\in[h]$, the set $J_i$ contains exactly one element $j_i$ of $D$.
  For each such $i$, the $a$ coordinates with support $J_i$ have the
  value $\sum_{j\in J_i}z_j=z_{j_i}\ne0$. So $G(z)$ has at least
  $a\pi h\ge q$ nonzero coordinates.
\end{itemize}
It remains to bound the block length and the running time. Before we
add the last copies of $\{1\}$, there are $ah+q$ supports, and by
Lemma~\ref{lem:isolation}(a), the total size of the distinct supports
is at most $q\,\polylog(q)$. So $L\le q\,\polylog(q)$. Also by
Lemma~\ref{lem:isolation}(a), we can compute the distinct sets $J_i$
and the map $i\mapsto J_i$ in $q\,\polylog(q)$ time, which gives the
distinct supports and the map $\ell\mapsto\key(\ell)$.
\end{proof}

\subsubsection{Proof of \Cref{lem:robust}}

We use two results on testing tensor codes. For a linear code
$\mathcal C\subseteq\mathbb F^{\,n}$ over a field $\mathbb F$, we write
$\mathcal C^{\otimes k}$ for the set of words on $[n]^k$ over
$\mathbb F$ all of whose lines are in $\mathcal C$.

\begin{theorem}[Hyperplane test {\cite[Theorem~2.6]{CMS20}}]\label{bb:cms}
  Let $\mathcal C\subseteq\mathbb F^{\,n}$ be a linear code of relative distance $\Delta$, and let $k\ge3$. For every word $w$ on $[n]^k$ over $\mathbb F$, we have
  \[
    \dist(w,\mathcal C^{\otimes k})\le 12\,\Delta^{-k}\;\mathbb E_{P}\big[\dist(w|_P,\mathcal C^{\otimes(k-1)})\big],
  \]
  where $P$ is a uniformly random axis-parallel hyperplane (a uniformly random axis and a uniformly random value for it), and $w|_P$ is the restriction of $w$ to $P$.
\end{theorem}

\begin{lemma}[Row and column distance lemma {\cite[proof of Claim~D.1]{Vid12}}]\label{bb:vid}
  Let $\mathcal C\subseteq\mathbb F^{\,n}$ be a linear code. For every matrix $A\in\mathbb F^{\,n\times n}$, if a fraction $\alpha$ of its rows and a fraction $\beta$ of its columns are not in $\mathcal C$, then $\dist(A,\mathcal C^{\otimes2})\le \alpha+\beta$.
\end{lemma}

These results are stated for linear codes over a field, while our
words have entries in $\Q^d$. So we first identify $\Q^d$ with a field
(\cref{lem:field}), then prove the statement over that field
(\cref{lem:robust-field}).

\begin{lemma}[Vector entries as field entries]\label{lem:field}
  Let $\mathbb F$ be a field containing $\Q$ with $\dim_\Q\mathbb F=d$
  (for instance $\Q(2^{1/d})$). We fix a basis of $\mathbb F$ over
  $\Q$, which identifies $\Q^d$ with $\mathbb F$, and we let
  $G_{\mathbb F}:=\{G(z):z\in\mathbb F^q\}\subseteq\mathbb F^L$. Then
  the following hold for every $r\ge1$:
  \begin{enumerate}[nosep,label=(\alph*)]
  \item $G_{\mathbb F}$ is a linear code over $\mathbb F$ of relative
    distance at least $\delta$.
  \item A word on $[L]^r$ over $\Q^d$ is a tensor codeword if and only
    if, as a word over $\mathbb F$, it is in $G_{\mathbb F}^{\otimes r}$.
  \item The distance between two words on $[L]^r$ is the same over
    $\Q^d$ and over $\mathbb F$.
  \end{enumerate}
\end{lemma}
\begin{proof}
The map $G$ has integer coefficients, so applying it to a vector over
$\mathbb F$ gives the same result as applying it to each coordinate in
the basis. So the codewords of $G$ over $\Q^d$ are exactly the
elements of $G_{\mathbb F}$, which is a linear code over $\mathbb F$,
and its relative distance is at least $\delta$ by \cref{lem:code}(b)
for the abelian group $\mathbb F$. This gives (a). For (b), by
Lemma~\ref{lem:tensor}(a,b), a word is a tensor codeword if and only if
all of its lines are codewords of $G$, that is, if and only if all of
its lines are in $G_{\mathbb F}$. For (c), an element of $\mathbb F$ is
zero if and only if it is the zero vector in $\Q^d$.
\end{proof}

For a word $Y$ on $[L]^r$ over $\mathbb F$ and an axis $i\in[r]$, let
$\rho^{(i)}(Y)$ be the probability that a uniformly random line of $Y$
along axis $i$ is not in $G_{\mathbb F}$, and let
$\rho_r(Y):=\frac1r\sum_{i=1}^r\rho^{(i)}(Y)$.

\begin{lemma}[Lines detect distance over a field]\label{lem:robust-field}
  For every $r\ge1$ and every word $Y$ on $[L]^r$ over $\mathbb F$, we
  have $\dist(Y,G_{\mathbb F}^{\otimes r})\le\kappa_r\,\rho_r(Y)$.
\end{lemma}

\begin{proof}[Proof of \cref{lem:robust}, assuming \cref{lem:robust-field}]
Let $Y$ be a word on $[L]^r$ over $\Q^d$, and suppose that the line
test rejects $Y$ with probability $\eta$. Then
$\eta\ge\max_i\rho^{(i)}(Y)\ge\rho_r(Y)$. So by
\cref{lem:field}(b,c) and \cref{lem:robust-field}, we have
$\dist(Y,G^{\otimes r})\le\kappa_r\,\rho_r(Y)\le\kappa_r\,\eta$.
\end{proof}

\begin{proof}[Proof of \cref{lem:robust-field}]
We first prove the bound when $r$ is a power of two, by induction on
$r$, and then we reduce the general case to this one by padding $Y$
with additional axes.

\emph{Powers of two.} Let $c_2:=2$, and let
$c_s:=144\,\delta^{-7s/4}c_{s/2}$ for every power of two $s\ge4$. We
show by induction on $s$ that for every power of two $s\ge2$ and every
word $w$ on $[L]^s$ over $\mathbb F$, we have
\begin{equation}\label{eq:pow2}
  \dist(w,G_{\mathbb F}^{\otimes s})\le c_s\,\rho_s(w).
\end{equation}
For $s=2$, the lines of $w$ are its rows and columns, so
Lemma~\ref{bb:vid} gives
$\dist(w,G_{\mathbb F}^{\otimes2})\le\rho^{(1)}(w)+\rho^{(2)}(w)=2\rho_2(w)$.

Now let $s\ge4$. We group the $s$ axes into four blocks of $s/4$ axes
each, and we view $w$ as a word on four ``big'' axes, each with
coordinate set $[L]^{s/4}$. Let
$\mathcal C:=G_{\mathbb F}^{\otimes(s/4)}$, which has relative distance
at least $\delta^{s/4}$ by Lemma~\ref{lem:tensor}(d). In this view,
$G_{\mathbb F}^{\otimes s}$ is $\mathcal C^{\otimes4}$, since in both
codes a word is a codeword if and only if all of its lines along the
original axes are in $G_{\mathbb F}$. We apply Theorem~\ref{bb:cms}
with $k=4$, and then with $k=3$ to each restriction $w|_P$, which is a
word on three big axes:
\[
  \dist(w,\mathcal C^{\otimes4})\le12\,\delta^{-s}\,\mathbb E_P\Big[12\,\delta^{-3s/4}\,\mathbb E_{P'}\big[\dist(w|_{P,P'},\mathcal C^{\otimes2})\big]\Big]
  =144\,\delta^{-7s/4}\;\mathbb E\big[\dist(w',G_{\mathbb F}^{\otimes s/2})\big].
\]
Here $w'$ is the word on $s/2$ axes that we obtain from $w$ by fixing
two uniformly random big axes to uniformly random values. By the
induction hypothesis, we have
$\dist(w',G_{\mathbb F}^{\otimes s/2})\le c_{s/2}\,\rho_{s/2}(w')$. Each
axis $i$ of $w$ remains an axis of $w'$ with probability $1/2$, and
given that it remains, a uniformly random line of $w'$ along axis $i$
is a uniformly random line of $w$ along axis $i$. Therefore,
\[
  \mathbb E\big[\rho_{s/2}(w')\big]=\frac2s\sum_{i=1}^s\frac12\,\rho^{(i)}(w)=\rho_s(w),
\]
which proves \eqref{eq:pow2}. Solving the recurrence for $c_s$, we get
$c_s=2\cdot144^{\,j-1}\delta^{-\frac72(s-2)}$ for $s=2^j$.

\emph{General $r$.} If $r=1$, then $\rho_1(Y)=1$ when
$Y\notin G_{\mathbb F}$, and the distance is $0$ when
$Y\in G_{\mathbb F}$, so $\dist(Y,G_{\mathbb F})\le\rho_1(Y)$. Now let
$r\ge2$, and let $\hat r:=2^{\lceil\log_2r\rceil}$, so that
$r\le\hat r<2r$. Let $\mathbf v:=G(\mathbf 1)\in\Z^L$ be the encoding
of the all-ones vector. Every entry of $\mathbf v$ is at least $1$,
because the supports are nonempty. For $\gamma\in[L]^{\hat r-r}$, let
$\lambda_\gamma:=\prod_i\mathbf v_{\gamma_i}\ge1$. We define a word
$Y'$ on $[L]^{\hat r}$ by $Y'(\alpha,\gamma):=\lambda_\gamma Y(\alpha)$
for $\alpha\in[L]^r$ and $\gamma\in[L]^{\hat r-r}$. We claim that
\[
  \dist(Y,G_{\mathbb F}^{\otimes r})\le\dist(Y',G_{\mathbb F}^{\otimes\hat r})
  \qquad\text{and}\qquad
  \rho_{\hat r}(Y')=\frac r{\hat r}\,\rho_r(Y)\le\rho_r(Y).
\]
\begin{itemize}
\item For the first claim, let $c'$ be a codeword of
  $G_{\mathbb F}^{\otimes\hat r}$ that is nearest to $Y'$. For each
  $\gamma$, the word $c'(\cdot,\gamma)$ is in
  $G_{\mathbb F}^{\otimes r}$, since its lines are lines of $c'$, and
  we have $Y'(\cdot,\gamma)=\lambda_\gamma Y$. Multiplying by the
  nonzero scalar $\lambda_\gamma$ maps $G_{\mathbb F}^{\otimes r}$ to
  itself and preserves distances, so
  $\dist(Y,G_{\mathbb F}^{\otimes r})=\dist(\lambda_\gamma Y,G_{\mathbb F}^{\otimes r})\le\dist(Y'(\cdot,\gamma),c'(\cdot,\gamma))$.
  Averaging over $\gamma$, the right-hand side becomes
  $\dist(Y',c')$.
\item For the second claim, a line of $Y'$ along one of the
  $\hat r-r$ added axes is a scalar multiple of $\mathbf v$, so it is
  in $G_{\mathbb F}$. A line of $Y'$ along one of the original axes is
  $\lambda_\gamma$ times a line of $Y$, so it is in $G_{\mathbb F}$ if
  and only if that line of $Y$ is.
\end{itemize}
By the two claims and \eqref{eq:pow2} for $\hat r$, we have
\[
  \dist(Y,G_{\mathbb F}^{\otimes r})\le\dist(Y',G_{\mathbb F}^{\otimes\hat r})\le c_{\hat r}\,\rho_{\hat r}(Y')\le c_{\hat r}\,\rho_r(Y).
\]
It remains to show that $c_{\hat r}\le\kappa_r$. Write $\hat r=2^j$.
Then $144^{j-1}\le256^{j}=\hat r^{\,8}\le(2r)^8$ and
$\frac72(\hat r-2)\le7r$, so
$c_{\hat r}\le2(2r)^8\delta^{-7r}\le\kappa_r$.
\end{proof}

\subsection{Randomness-Efficient Amplification}\label{app:amplify}

Here we prove the amplification lemma that we use in
\Cref{sec:verify}.

\begin{lemma}[Randomness-efficient amplification]\label{lem:amplify}
  Let $\mu\ge1$ be an integer, and let $0<\rho\le1$. There are
  $M=O(\mu^2/\rho)$ strings $a_1,\ldots,a_M\in\{0,1\}^\mu$ with the
  following property. For every set $R\subseteq\{0,1\}^\mu$ with
  $|R|\ge\rho\,2^\mu$, a uniformly random $z\in\{0,1\}^\mu$ satisfies
  $z\oplus a_i\in R$ for some $i\in[M]$ with probability at least
  $2/3$. Moreover, after a preprocessing step that takes
  $\poly(\mu/\rho)$ time, each string $a_i$ can be computed in
  $\mu\polylog(\mu/\rho)$ time.
\end{lemma}

\begin{proof}
We take the strings to be a small-bias set, and we apply the expander
mixing lemma to the Cayley graph that they generate.

Let $Q$ be the smallest power of two with
$Q^2\rho\ge 3\max\{1,\mu-1\}^2$, so that $Q^2=O(\mu^2/\rho)$. By the
small-bias construction of Alon, Goldreich, H{\aa}stad, and Peralta
\cite[Proposition~3]{AGHP92}, there is a list of $M:=Q^2$ strings
$a_1,\ldots,a_M\in\{0,1\}^\mu$ with bias at most
$\varepsilon:=(\mu-1)/Q$. The strings are indexed by pairs $(x,y)$ of
elements of the field with $Q$ elements, and the $i$-th bit of the
string for $(x,y)$ is the inner product modulo $2$ of the binary
representations of $x^i$ and $y$. To compute in this field, we need an
irreducible polynomial of degree $\log_2Q$ over the field with two
elements, which we find by exhaustive search in $\poly(Q)$ time. After
that, each string takes $\mu$ multiplications in the field, which is
$\mu\polylog(Q)$ time. Consider the Cayley graph on
$\{0,1\}^\mu$ with an edge from $z$ to $z\oplus a_i$ for every
$i\in[M]$. This graph is $M$-regular, and the small-bias property
implies that every nontrivial eigenvalue has absolute value at most
$\varepsilon M$.

Let $B$ be the set of strings $z$ such that $z\oplus a_i\notin R$ for
every $i$, and write $p:=|R|/2^\mu\ge\rho$ and $b:=|B|/2^\mu$. There
are no edges between $B$ and $R$, so the expander mixing lemma
\cite[Lemma~4.15]{Vad12} gives $bp\le\varepsilon\sqrt{bp}$. Therefore,
\[
b\le\frac{\varepsilon^2}{p}
\le\frac{(\mu-1)^2}{Q^2\rho}
\le\frac13. \qedhere
\]
\end{proof}

\subsection{Fast Matrix Multiplication}\label{app:mm}

Here we prove \cref{lem:rect-mm,lem:inner} from
\Cref{sec:complexities}.

\begin{proof}[Proof of \cref{lem:rect-mm}]
  By \cite[Theorem~1.2]{ABZ26} (which builds on
  \cite{OAI26,Uzn26}; see also \cite{Pas26}), for every $\eps>0$, the matrix
  multiplication tensors of shapes $\langle h,h,h\rangle$,
  $\langle h^2,h^2,h\rangle$ and $\langle h,h^3,h\rangle$ have rank
  $O(h^{9/4+\eps})$, $O(h^{4+\eps})$ and $O(h^{49/12+\eps})$ over
  $\Q$, respectively. The rank of a matrix multiplication tensor does
  not change when we permute its three dimensions
  \cite[Lemma~5.5]{Bla13}. In particular, the
  tensor of shape $\langle h,h^2,h^2\rangle$ has the same rank as the
  tensor of shape $\langle h^2,h^2,h\rangle$.

  A bound of $R$ on the rank of the tensor of shape
  $\langle a,b,c\rangle$ means that there is an \emph{identity} with
  $R$ multiplications for this shape, that is, a way to compute the
  product of an $a\times b$ matrix and a $b\times c$ matrix from $R$
  products, each of a linear combination of entries of the first
  matrix by a linear combination of entries of the second matrix. Such
  an identity gives an algorithm with the stated number of operations
  by the standard recursive construction (see the proof of
  \cite[Theorem~5.2]{Bla13}, which is for square matrices and applies
  to the other shapes in the same way): we fix one identity for
  matrices of a constant size, and we apply it recursively. Its number
  of multiplications is at least the number of entries of each of its
  matrices, so the multiplications at the leaves of the recursion
  dominate the additions. Since each multiplication is of this form,
  the algorithm also applies when the entries are blocks.
\end{proof}

\begin{proof}[Proof of \cref{lem:inner}]
The idea is to cut the product into blocks whose shape is a
coordinatewise product of the three shapes in \cref{lem:rect-mm}(b,c),
so that we can multiply a block by applying those algorithms one
inside the other. Let
\[
  z:=\min\{b,u/b\},\qquad h:=b/z,\qquad
  a:=\min\{z,\max\{1,r/b\}\},\qquad e:=z/a ,
\]
and note that $z,h,a,e\ge1$, that $ae=z$, and that $aeh=b$. We cut the
product of shape $\langle r,k,c\rangle$ into block products of shape
\[
  \langle ba,\;b^3/z,\;be\rangle
  =\langle a^2eh,\;a^2e^2h^3,\;ae^2h\rangle .
\]
(We round $a$, $e$ and $h$ up to integers and pad the matrices with
zeros, which changes each dimension by at most a constant factor.)

First, we bound the number of block products. The inner dimension of
a block is $b^3/z=\max\{b^2,b^4/u\}$, which is at most $k$ by the
assumptions of the lemma, so we cut the inner dimension into at most
$2kz/b^3$ pieces. For the outer dimensions, let $V:=u/(bz)$, and note
that $V\ge1$. The number of pairs of a row block and a column block is
at most
\[
  \Big(1+\frac{r}{ba}\Big)\Big(1+\frac{c}{be}\Big)
  =1+\frac{r}{ba}+\frac{ca}{bz}+\frac{rc}{b^2z},
\]
and each of the four terms is at most $JV$:
\begin{itemize}[nosep]
\item The first term is $1\le JV$.
\item For the second term, if $a=z$, then $r/(ba)\le Ju/(bz)=JV$.
  Otherwise, we have $a\ge r/b$, so $r/(ba)\le1$.
\item For the third term, if $a=1$, then $ca/(bz)\le Ju/(bz)=JV$.
  Otherwise, we have $a\le r/b$, so $ca\le rc/b\le Ju$, and again
  $ca/(bz)\le JV$.
\item For the fourth term, we have $rc/(b^2z)\le Jub/(b^2z)=JV$.
\end{itemize}
So the number of block products is at most
$4JV\cdot2kz/b^3=8J\cdot uk/b^4$.

Next, we bound the cost of one block product. The shape of a block is
the coordinatewise product
\[
  \langle a^2eh,\;a^2e^2h^3,\;ae^2h\rangle =
  \langle a^2,a^2,a\rangle\cdot
  \langle e,e^2,e^2\rangle\cdot
  \langle h,h^3,h\rangle .
\]
So we can view a block product as a product of shape
$\langle a^2,a^2,a\rangle$ whose entries are blocks, each of which is
a product of shape $\langle e,e^2,e^2\rangle$ whose entries are
matrices of shape $\langle h,h^3,h\rangle$. We apply
\cref{lem:rect-mm}(b) to the first two shapes, which leaves
$O((ae)^{4+\eps})=O(z^{4+\eps})$ products of shape
$\langle h,h^3,h\rangle$. The additions of blocks in these two
algorithms cost $O(z^{4+\eps}h^4)$ operations in total, since every
block has at most $e^4h^4$ entries in the first algorithm and at most
$h^4$ entries in the second.

It remains to compute the products of shape
$\langle h,h^3,h\rangle$, for which we use the definition of $\xi$.
Their factors are not binary matrices: their entries are rational
numbers with $\polylog(T)$ bits, since the entries of the given
matrices are integers with $O(\log T)$ bits and the algorithms of
\cref{lem:rect-mm}(b) are fixed for a fixed $\eps$. So we multiply
each factor by a common denominator, which makes its entries integers
with $\polylog(T)$ bits, and we write it as a sum $\sum_iw_iM_i$ of
$\polylog(T)$ binary matrices $M_i$, where each weight $w_i$ is a
power of two or the negative of a power of two. To do this, we write the factor as $M^+-M^-$, where $M^+$ consists of
its positive entries (with zeros elsewhere) and $M^-$ consists of the absolute values of its negative entries (with zeros elsewhere). Then we write each of $M^+$ and $M^-$ as $\sum_j2^jM_j$, where the binary
matrix $M_j$ consists of the $j$-th bits of the entries. The product of two
such factors is $\sum_{i,i'}w_iw'_{i'}\,M_iM'_{i'}$, so we obtain it
from $\polylog(T)$ products of binary matrices of shape
$\langle h,h^3,h\rangle$, each of which takes time $O(h^{\xi})$.
Thus, one block product takes time
\[
  O\big(z^{4+\eps}h^{\xi}\big)\cdot\polylog(T)
  =O\big(b^{4+\eps}h^{\xi-4}\big)\cdot\polylog(T)
  \le O\big(b^{\xi+\eps}\big)\cdot\polylog(T),
\]
where we use $zh=b$, $h\le b$ and $\xi\ge4$. Multiplying by the number
of block products, we conclude that the product of shape
$\langle r,k,c\rangle$ takes time
$O(J\cdot uk\cdot b^{\xi-4+\eps})\cdot\polylog(T)$.
\end{proof}

\paragraph{A single algorithm for all $\eps$.} To obtain
\Cref{thm:fast-ma} at the end of \Cref{sec:complexities}, we use that
there exists a single algorithm that multiplies matrices of shape
$\langle h,h^3,h\rangle$ in time $h^{49/12}\cdot T^{o(1)}$ for every
$h\le T$ (and similarly for the shapes in \cref{lem:rect-mm}(b)). The
proof of \cref{lem:rect-mm} fixes one identity and applies it
recursively. Such an algorithm instead searches for an identity for
$O(\log T)$ steps, and it applies the best identity that it finds
recursively (or multiplies the matrices directly from the definition
if it finds none). An identity that is found within $O(\log T)$ steps
has a description of $O(\log T)$ bits, so the size of its matrices,
its number of multiplications, and the bit lengths of its coefficients
are all $O(\log T)$, and the recursion has only $\polylog(T)$
overhead. Since identities with exponent $49/12+\eps$ exist for every
$\eps>0$, the exponent of the identity that the search finds tends to
$49/12$ as $T$ grows.

\subsection{Numerical Checks for \Cref{sec:linear-lb}}\label{app:numbers}

We verify the inequalities used in \Cref{sec:linear-lb}.

\paragraph{The constants.} Recall that $r=\frac57$,
$R=\frac{341}{140}$, $q=\frac{21}{10}$ and $K=\frac{341}{100}$. We
have
\[
  h(q)=\frac{17}{10}>\frac75=\frac1r,\qquad
  2h(q)=\frac{17}{5}<K,\qquad
  \psi^6(R)=\frac{7877}{3780}<q,\qquad
  \sum_{i=0}^{10}r^i=\frac72\Big(1-\Big(\frac57\Big)^{11}\Big)>K .
\]
The last inequality gives $d_0>1+Kx_1>2x_1$ for $k=11$. Moreover,
since $2<R<\frac52$, \cref{lem:lb-reduce} gives
$2<\psi^i(R)<\frac52$ for every $i\ge0$.

\paragraph{Small positive $\delta$ and $\eps$.} Recall that
$c=2+\delta$, $\eta=\delta$ and $\sigma=\eta d_0$. The proof of
\Cref{thm:linear-lb} applies a fixed sequence of speedup and slowdown
rules. We show that this sequence remains valid, and gives the same
bounds, for sufficiently small $\delta>0$ and $\eps>0$.

We start with the running times. With $\delta>0$, the speedup rule introduces
quantifier blocks with exponents $x_j+\sigma$ in place of $x_j$, and
each slowdown has time exponent $c(p+\eps)$ in place of $2p$. For
example, consider a step of \cref{lem:lb-reduce} at the block with
exponent $x_j+\sigma$, when the final $\DTISP$ computation has time
exponent $t$. Applying the speedup rule with parameter $x_j$, followed
by the slowdown rule, changes this time exponent to
\[
c\left(
(x_j+\sigma)\, h\left(\frac{t-x_j}{x_j+\sigma}\right)
+\frac{\sigma}{2}+\eps
\right),
\]
which equals $\psi(\tau)x_j$ when $\delta=\eps=0$ and $t=\tau x_j$.
In the same way, every time exponent that appears in the proof is a
continuous function of $\delta$ and $\eps$. With $\delta=\eps=0$, the
inequalities between time exponents that the proof uses are
$\psi^6(R)<q$, $2h(q)<K$, $2<R$ and $d_1<d_0$, all of which are
strict. So they continue to hold for sufficiently small $\delta$ and
$\eps$.

Next, we check that the rules can still be applied. The speedup rule
requires $x\le d-1$ and
$b\ge\sigma$, and the slowdown rule requires $d\ge b$ and
$b\ge2\sigma$. With $\delta=\eps=0$, the conditions $x\le d-1$ and
$d\ge b$ hold with strict inequality in
\cref{lem:lb-reduce,lem:lb-remove}, because $\psi^i(R)>2$ for every
$i$ and $q>1$. So they continue to hold for sufficiently small
$\delta$ and $\eps$. The conditions $b\ge\sigma$ and $b\ge2\sigma$
hold because every quantifier block has exponent at least $1$, and
$\sigma\le\frac12$ for sufficiently small $\delta$. For the first $k$
speedups and the first slowdown, the conditions do not depend on
$\delta$: before the $j$-th speedup, the final $\DTISP$ computation
has time exponent $1+\sum_{i=j}^kx_i\ge x_j+1$, and the first slowdown
has $d=b=1$.

Finally, we check the space bounds. An application of the slowdown
rule gives a simulation
with space $n^{\eta(p+\eps)}$, where $p$ is the parameter of the rule.
With $\delta=0$, the slowdowns in \cref{lem:lb-reduce} have
\[
p\le h(R-1)x_j=\frac{673}{560}x_j<\frac54x_j,
\]
and the slowdowns that remove the quantifier blocks in
\cref{lem:lb-remove} have $p=h(q)x_j=\frac{17}{10}x_j$. The first
slowdown, which removes the block $(\overline Q_kn^0)_1$, has $p=1$.
Thus every such $p$ satisfies $p<2x_1<d_0$, so the resulting space
bounds are at most $n^{\eta d_0}=n^\sigma$ for sufficiently small
$\delta$ and $\eps$. The last slowdown has $p<d_1$, which gives space
at most $n^{\eta d_1}$.

\end{document}